\documentclass[aps,physrev,reprint,superscriptaddress]{revtex4-2}

\usepackage{amsmath}
\usepackage{amssymb}
\usepackage{amsfonts}
\usepackage{mathrsfs}
\usepackage{bm}

\usepackage{graphicx}
\usepackage{tikz}
\usepackage{xcolor}

\usepackage{booktabs}
\usepackage{multirow}
\usepackage{supertabular}

\usepackage{comment}
\usepackage[normalem]{ulem}
\usepackage{enumerate}

\newcounter{subfigure}[figure]

\newenvironment{subfigure}[2][t]
{%
    \begin{minipage}[#1]{#2}%
}
{%
    \end{minipage}%
}

\newcommand{\phantomsubcaption}{%
    \refstepcounter{subfigure}%
}

\newcommand{\subcaptionbox}[2]{%
    \refstepcounter{subfigure}%
    #2%
}

\tikzset{
    panellabel/.style={
        font=\bfseries\large,
        anchor=north west,
        inner sep=2pt
    }
}

\newcommand{\panelimage}[2]{%
\begin{minipage}[t]{\linewidth}
\raggedright\textbf{#1}\par\vspace{0.5mm}
\centering
\includegraphics[width=\linewidth,height=0.24\textheight,keepaspectratio]{#2}
\end{minipage}%
}

\newcommand{\orientationwheel}{%
\begin{tikzpicture}[every node/.style={font=\scriptsize}]
\foreach \i/\col in {0/red,1/yellow,2/green,3/cyan,4/blue,5/magenta}{%
  \foreach \h in {0,1}{%
    \pgfmathsetmacro{\a}{30*\i+180*\h}
    \pgfmathsetmacro{\b}{\a+30}
    \fill[\col] (0,0) -- (\a:0.9cm) arc[start angle=\a,end angle=\b,radius=0.9cm] -- cycle;
  }
}
\fill[white] (0,0) circle[radius=0.35cm];
\draw[thin] (0,0) circle[radius=0.9cm];
\node at (0,0) {$\theta$};
\node[anchor=west] at (1.05,0) {$0$};
\node[anchor=east] at (-1.05,0) {$\pi$};
\node[anchor=south] at (0,1.05) {$\pi/2$};
\node[anchor=north] at (0,-1.05) {$3\pi/2$};
\end{tikzpicture}%
}

\def\non{\nonumber}

\def\b{\bigtriangledown}
\def\nab{\nabla}

\def\a{\alpha}

\newcommand{\col}[1]{%
    \left[
    \begin{matrix}
        #1
    \end{matrix}
    \right]
}

\begin{document}



\title{Bacterial colonies with deformable cells: Order, defects, and persistent homology}


\author{Hiroshi Horii}

\affiliation{
Universit\'e C\^ote d'Azur,
CNRS,
Observatoire de la C\^ote d'Azur,
Laboratoire Lagrange,
Nice, France
}


\author{Anupam Sengupta}
\email{Contact author: anupam.sengupta@uni.lu}
\affiliation{
Physics of Living Matter,
Department of Physics and Materials Science,
University of Luxembourg,
162 A, Avenue de la Fa\"{i}encerie,
L-1511 Luxembourg, Luxembourg
}
\affiliation{
Institute for Advanced Studies,
University of Luxembourg,
2, Avenue de l'Universit\'e,
L-4365 Esch-sur-Alzette, Luxembourg
}
\affiliation{
Institute of Microbiology,
Department for Environment,
Constructions and Design,
University of Applied Sciences and Arts
of Southern Switzerland (SUPSI),
Via Flora Ruchat-Roncati 15,
6850 Mendrisio, Switzerland
}

\begin{abstract}

Expanding bacterial colonies comprising rod-shaped cells form nematically ordered domains, generating topological defects which regulate structural organization, stress relaxation, and transport in growing biofilms. Existing models treat bacteria largely as rigid rods, neglecting their mechanical deformability. Here, we investigate how cellular compliance influences ordering, defect formation, and nematic micro-domain distributions in expanding bacterial colonies. Using an agent-based biomechanical model of growing and dividing cells, modeled as chains of disks connected by linear and torsional springs, we vary the bending stiffness, \(k_{t}\), over a 40-fold range (\(k_t = 200\)–\(8000\)). We demonstrate that cellular compliance fundamentally alters active nematic behavior beyond the predictions of hard-rod models, by shifting the balance among elastic relaxation, local alignment, and growth-induced stresses. Specifically, deformable cells generate higher defect densities (defect count normalized by the colony area), which for large colonies scale approximately as an inverse square-root of the bending stiffness, \(\rho_{\mathrm{d}} \sim k_t^{-0.455}\), for both \(+1/2\) and \(-1/2\) topological charges. Cell deformability further controls the morphology of nematic micro-domains, wherein the mean micro-domain area increases as a power law with \(k_{t}\) in large colonies, with the corresponding domain-area distributions exhibiting an exponential tail, \(P(A) \sim \exp(-A/A^{*})\), whose characteristic area, \(A^{*}\), grows with the cell stiffness. Betti-number analysis of the emerging nematic-order regions reveals that colonies with softer cells form more numerous, fragmented defect networks, whereas stiffer, straighter cells maintain greater topological connectivity. Taken together, our results show that cell deformability governs growth-induced mechanical frustration across scales, driving local nematic ordering, defect proliferation, domain fragmentation, and self-organized defect network at the colony-scales. These findings establish cell compliance as a key parameter controlling the spatiotemporal dynamics of expanding microbial active matter.

\end{abstract}

\maketitle

\section{Introduction}

Active matter comprises systems of interacting constituents that continuously consume energy and generate mechanical stresses, giving rise to collective behaviors that are fundamentally different from those of systems at thermodynamic equilibrium \cite{marchetti2013hydrodynamics, doostmohammadi2018active}. From cytoskeletal filaments and bacterial suspensions to dense microbial populations, active systems exhibit complex spatiotemporal patterns, collective flows, and spontaneous organization across multiple length scales. Active nematics, in which elongated constituents exhibit structural and dynamic ordering, retain the symmetry of a nematic director, for which orientations \(n\) and \(-n\) are equivalent. Unlike passive liquid crystals, active nematics are continuously driven away from equilibrium by internally generated stresses, resulting in persistent fluctuations, instabilities, and the spontaneous formation and annihilation of topological defects \cite{doostmohammadi2018active, giomi2013defect, giomi2014defect, shankar2022topological, sengupta2020microbial}. These defects, most commonly characterized by half-integer topological charges of \(+1/2\) and \(-1/2\) in two dimensions, play an essential role in determining the collective organization, dynamics, and transport properties of active systems. Understanding the mechanisms governing their formation, evolution, and spatial organization is therefore central to understanding the physics of active nematics.

Expanding bacterial colonies provide a particularly interesting biological realization of active nematic systems. In densely packed populations of rod-shaped bacteria, continuous cell growth and division generate mechanical interactions that drive collective rearrangements and spontaneous nematic ordering \cite{you2018geometry, dell2018growing, doostmohammadi2016defect, dhar2022selfregulation, shimaya2022tilt}. As the colony expands, local orientational domains emerge and evolve, while regions of reduced nematic order give rise to topological defects and complex defect patterns. It has been experimentally demonstrated that growing bacterial colonies exhibit nematic ordering, the formation of orientational micro-domains, and the continuous generation of topological defect pairs \cite{you2018geometry, dell2018growing, rani2024growing, yokoyama2026biofilm}. Subsequent theoretical and experimental investigations have established the importance of mechanical interactions, growth-induced stresses, and orientational elasticity in determining colony morphology and the characteristic size of nematic micro-domains \cite{you2018geometry, you2019monomultilayer, farrell2013mechanically, doostmohammadi2016defect,riedel2025bacterial}. The continuous elongation, division, and mechanical interaction of neighboring cells generate a dynamically evolving environment in which orientational order, defect proliferation, and spatial organization are intrinsically coupled \cite{volfson2008biomechanical, dhar2022selfregulation, dinezio2024synergistic, wittmann2023collective, Isensee2022,yokoyama2026biofilm}. So far, theoretical and computational studies have successfully reproduced several aspects of bacterial colony dynamics using both agent-based models and continuum descriptions \cite{boyer2011buckling, orozcofuentes2013order, grant2014role, winkle2017modeling, schwarzendahl2022active}, yet an important aspect of bacterial mechanics remains largely unexplored: the intrinsic deformability of individual cells and its consequences for collective nematic organization in expanding biofilms.

Theoretical descriptions of growing bacterial colonies represent individual bacteria as rigid or nearly rigid rod-like particles \cite{dell2018growing, you2018geometry, doostmohammadi2016defect, farrell2013mechanically, boyer2011buckling, orozcofuentes2013order}. While these approaches capture essential features of bacterial populations \textit{in silico}, in reality, bacterial cells are mechanically compliant, allowing cells to adapt their shape and curvature in response to physico-chemical cues. Their deformability arises from an interplay of cell wall mechanics, internal turgor pressure, and physiological conditions, enabling cells to accommodate the diverse constraints during the growth and division processes \cite{morris2008biomechanical, huang2008cell, kuroda2025effects, hadjifrangiskou2023active, riedel2025bacterial}. In a packed colony, individual cells experience continuous mechanical interactions with their neighbors, which can induce spontaneous bending and deformation, in a spatially-varying manner \cite{wittmann2023collective, Schamberger2023}.  Consequently, the mechanical response of a bacterial colony may depend not only on cell length, aspect ratio, and growth dynamics, but also on the bending stiffness of its constituent cells. This raises a fundamental question: how does mechanical compliance of individual cells influence self-organization and emergence topological defects during colony expansion?

The role of mechanical compliance in active systems has received increasing attention in recent years. Previous studies have investigated flexible self-propelled particles, deformable active filaments, and semiflexible biological structures, demonstrating that internal degrees of freedom can substantially influence collective motion, clustering, intracellular transport, and the emergence of different dynamical states \cite{iseleholder2015self,mueller2019emergence,hadjifrangiskou2023active,Sengupta2022}. These investigations highlight the importance of internal mechanical degrees of freedom in determining the collective behavior of active constituents. While flexible active filaments concern the interplay between bending rigidity, self-propulsion, and steric interactions \cite{iseleholder2015self,Pfreundt2023}, bacterial colonies are characterized by growth-induced mechanical stresses. Some individual-based approaches have considered deformable bacterial morphologies and mechanical interactions in growing microbial populations \cite{winkle2017modeling, storck2014variable}, alongside studies on the bacterial cell mechanics which have highlighted the importance of cell-wall elasticity and mechanical regulation of cellular shape \cite{morris2008biomechanical, huang2008cell}. Nevertheless, the bending of individual cells in a growing bacterial colony can emerge dynamically from the mechanical interactions generated by growth, division, and crowding, rather than being imposed through a prescribed curvature or an intrinsic preferred shape \cite{Araujo2023,wittmann2023collective}. This distinction is important since deformation of cells is not necessarily a fixed geometrical property; rather, it can evolve continuously in response to local physico-chemical cues.  

Beyond the formation of topological defects, cellular deformability may also influence the characteristic length scales and spatial connectivity of nematic organization, resulting in complex anisotropic fluid dynamics \cite{you2018geometry,yaman2019emergence, sengupta2020microbial, Dias2017}. In active nematics, the balance between orientational elasticity, active stresses, and local mechanical interactions determines the characteristic scales over which orientational order is maintained. Allowing individual cells to bend introduces an additional microscopic degree of freedom that may modify this balance. Softer cells can accommodate local geometric constraints through deformation, potentially generating greater variability in their orientations, thus increasing the spatial heterogeneity of the nematic field. Conversely, stiffer cells resist bending and may maintain more persistent straight configurations, potentially promoting larger regions of coherent orientational order. These competing effects suggest that bending stiffness could regulate not only the abundance of topological defects but also the characteristic size and statistical organization of nematic micro-domains within an expanding colony. In particular, understanding whether defect density and domain size exhibit systematic scaling relationships with cellular bending stiffness could provide a quantitative connection between single-cell mechanics and collective orientational connectivity and organization.

Analysis of spatial connectivity and topology of regions with similar attributes (e.g., regions where nematic order is locally suppressed) may provide valuable biomechanical insights at the scale of the system. For example, colonies with comparable defect densities may exhibit different arrangements of low-order regions, ranging from isolated and fragmented structures to extended, interconnected networks. Although conventional metrics like the defect density, charge, and dynamics provide essential information about orientational singularities, they do not capture the colony-scale spatial organization. Concepts from Topological Data Analysis (TDA), namely, persistent homology and Betti numbers, can reveal such missing structural features which are not captured by conventional geometrical or statistical descriptors \cite{carlsson2009topology,ghrist2008barcodes,
otter2017roadmap,porter2023topology}. Of particular significance is the Betti number, which provides a quantitative description of the topology of spatial regions, with the zeroth Betti number, $\beta_{0}$, characterizing the number of connected components, and the first Betti number, $\beta_{1}$, quantifying the number of independent loops or holes in two dimensions \cite{edelsbrunner2010computational, ghrist2008barcodes}. TDA has provided valuable insights in a range of biological systems \cite{rocks2021hidden,nardini2021topological,bukkuri2021applications,andreeva2023machine, bhaskar2023topological}, yet its application in the analysis of proliferating microbial systems has been limited so far. 

\begin{figure}[!tbp]
\centering
\includegraphics[width=\columnwidth]{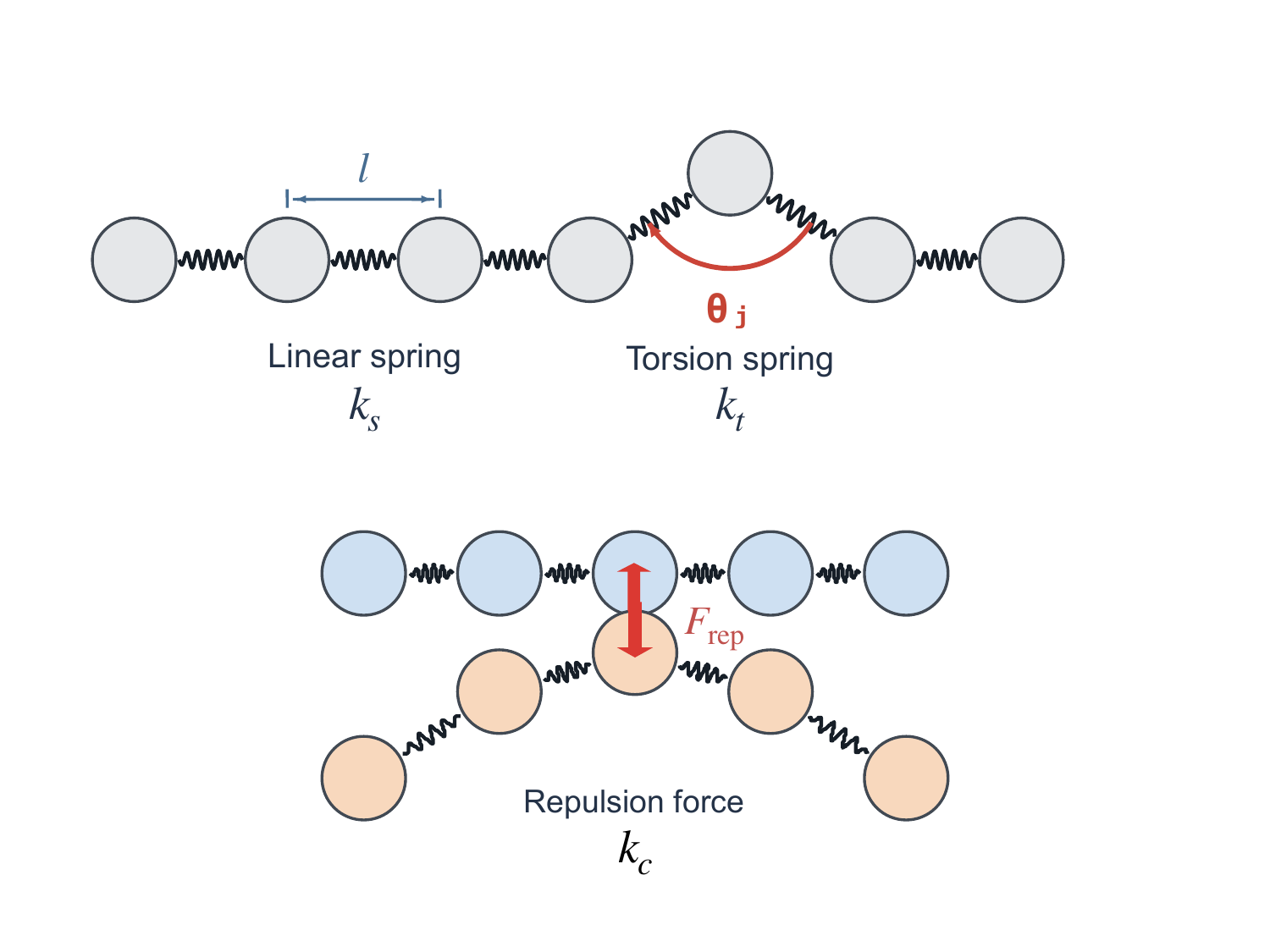}
\caption{
\textbf{Schematic depiction of the modeled deformable bacterial cell.}
Each bacterium is represented as a chain of disks connected by linear springs with stiffness $k_s$ and rest length $l$.
A torsion spring with stiffness $k_t$ controls the bending angle $\theta_j$ between adjacent segments.
Repulsion force $F_{\rm rep}$ between different bacterial chains is characterized by the coefficient $k_c$.
}
\label{fig:linear_torsion_schematic}
\end{figure}

In this work, we investigate how the bending stiffness of individual bacterial cells controls the self-organization and emergence of topological defects within expanding bacterial colonies. We employ an agent-based biomechanical model in which growing and dividing bacteria are represented as chains of disks connected by linear and torsional springs. The torsional interactions allow individual cells to bend dynamically in response to mechanical interactions with neighboring cells, while the bending stiffness $k_t$ controls their resistance to deformation. By systematically varying $k_t$ over a 40-fold range, from 200 to 8000, we investigate how cellular compliance influences local to global nematic behavior during colony expansion. This allows us to examine the role of growth-induced mechanical interactions, independent of active swimming or propulsion-driven effects. By connecting individual-cell mechanical compliance with defect proliferation, nematic domain morphology, and the topological connectivity at colony-scale, this study provides a quantitative framework for understanding the role of cellular deformability in growth-driven active matter. More broadly, our findings highlight the importance of incorporating single-cell attributes realistically, to better understand the emergence of order and topological connectedness in expanding bacterial colonies.

\section{Modeling Deformable Bacterial Cells}

We develop an agent-based model to capture the mechanics of growth and division of soft and deformable bacterial cells, resulting in the formation of a two-dimensional colony and its areal expansion. This allows us to capture the collective dynamics and emergent topological manifestations across scales, which arise from the growth and division of the rod-shaped individuals. Several mechanical models have been developed to understand the collective behavior of bacteria \cite{volfson2008biomechanical, grant2014role, janulevicius2010cell, janulevicius2015short,doumic2020purely}. In particular, Grant et al. \cite{grant2014role} represented growing and dividing bacteria as deformable chains of spheres, assuming linear cell elongation. Moreover, Janulevicius et al. \cite{janulevicius2010cell, janulevicius2015short} used linear and torsion springs to model flexible rod-shaped bacteria without considering cell growth or division. Here, we represent each deformable bacterium as a chain of disks connected by linear and torsion springs and incorporate cell elongation based on an exponential growth law and cell division. Specifically, a linear spring provides axial stiffness $k_s$, while a torsion spring provides bending stiffness $k_t$ so that bacteria remain nearly straight. Growth is implemented by inserting a new disk at set intervals; once a length threshold is reached, the chain splits into two daughter cells. When colonies emerge, bacteria contact and push against one another. Therefore, we include short-range steric repulsion with strength $k_c$. These elements are used in our mechanical model and described as follows: Section~\ref{sec:force_model} details the forces and equations of motion, Section~\ref{sec:growth_model} specifies the growth and division rules, and Section~\ref{sec:colony_generation} explains the definition of colony generation. The symbols and simulation parameters used in this study are summarized in Table~\ref{tab:glossary}.

\subsection{Mechanical agent-based model}
\label{sec:force_model}
Based on the mechanical interactions illustrated in Fig.~\ref{fig:linear_torsion_schematic}, let $X_j^k$ be the center position of a disk with radius $R$. Here, $j$ $\{j\in\mathbb{N}| 1\leq j\leq N^k(t)\}$ indexes the disks along the chain of the bacterium, with $N^k(t)$ representing the number of disks in a bacterium at time $t$. Also, $k$ $\{k \in\mathbb{N}| 1\leq k\leq M(t)\}$ is the bacterium number, and $M(t)$ is the number of bacteria in a system. In the following, we introduce the details of internal forces and external forces to describe our model.

\subsubsection{Linear spring}
In our model, we consider two adjacent disks which are interconnected by a linear spring with a stiffness constant, $k_s$, and a rest length $l$. We use the linear spring energy of a bacterium to compute the local force, wherein a single spring’s energy depends on the distance between two adjacent disks as well as the rest length of the spring. This is given by

\begin{equation}
	E_{j, \rm linear}=\frac{1}{2}k_s \left(\frac{(|X_{j+1}-X_{j}|-l)^2}{l^2}\right).
\end{equation}
Then, the total energy of the linear springs in the system is calculated as
\begin{equation}
	\label{eq:linear_energy}
	E_{ \rm linear}=\frac{1}{2}k_s \sum_{k=1}^{M(t)}\sum_{j=1}^{N_k(t)-1}\left(\frac{(|X^k_{j+1}-X^k_{j}|-l)^2}{l^2}\right).
\end{equation}

Finally, taking the gradient of the energy with respect to $X_j^k$ yields the force of the linear spring given by

\begin{equation}
\begin{aligned}
F_{\mathrm{linear},j}^k
&=\frac{k_s}{l^2}\Bigg[
\frac{|X_{j+1}^k-X_j^k|-l}
{|X_{j+1}^k-X_j^k|}\times(X_{j+1}^k-X_j^k)\\
&\quad+
\frac{|X_{j-1}^k-X_j^k|-l}
{|X_{j-1}^k-X_j^k|}\times(X_{j-1}^k-X_j^k)
\Bigg].
\end{aligned}
\label{eq:linear_force}
\end{equation}

with $j$ $\{j\in\mathbb{N}| 2\leq j\leq N(t)-1\}$. 

When $j=1, N(t)$, which are the edges of the chains, the disk is impacted by only one linear spring, such that the force at the edge disk is given by

\begin{eqnarray}
	F^k_{\mathrm{linear},1}&=&k_s \left(\frac{|X^k_{2}-X^k_{1}|-l}{l^2}\right)\frac{X^k_{2}-X^k_{1}}{|X^k_{2}-X^k_{1}|}\non\\
	F^k_{\mathrm{linear},N}&=&-k_s \left(\frac{|X^k_{N}-X^k_{N-1}|-l}{l^2}\right)\frac{X^k_{N}-X^k_{N-1}}{|X^k_{N}-X^k_{N-1}|}
\end{eqnarray}


\subsubsection{Torsion spring}

By creating a straight-line configuration of bacteria, we introduce the torsion spring, which is defined by the angle formed between three adjacent disks. This spring is characterized by an angular stiffness $k_t$. To calculate the torsion spring over three disks, we decompose the forces into two components: parallel and perpendicular directions. The torsion spring force is then defined between the disk numbers $j-1,j,j+1$. The restoring torque of the torsion spring $\tau_{\{j-1,j,j+1\}}$ is thus given by
\begin{equation}
	\tau_{\{j-1,j,j+1\}} = -k_t \sin(\theta_j - \theta_0),
\end{equation}

where $\theta_j$ is the angle formed by $X_{j-1}^k,X_{j}^k,X_{j+1}^k$, and the rest angle is $\theta_0$. 

In our case, the rest angle is $\theta_0=\pi$, which implies that the three adjacent disks are aligned in a straight line. By decomposing the torque, we describe parallel and perpendicular components, which are given by

\begin{equation}
	\tau^k_{\parallel, \{j-1, j, j+1\}} = k_{t_{\parallel}} \left( \frac{(X_{j+1}^k - X_j^k) \cdot (X_{j-1}^k - X_j^k)}{|X_{j+1}^k - X_j^k||X_{j-1}^k - X_j^k|} - \cos(\theta_0) \right)
\end{equation}

\begin{equation}
	\tau^k_{\perp, \{j-1, j, j+1\}} = k_{t_{\perp}} \left( \frac{(X_{j+1}^k - X_j^k) \wedge (X_{j-1}^k - X_j^k)}{|X_{j+1}^k - X_j^k||X_{j-1}^k - X_j^k|} - \sin(\theta_0) \right),
\end{equation}

where $\tau^k_{\parallel, \{j-1, j, j+1\}}$ is parallel component and $\tau^k_{\perp, \{j-1, j, j+1\}} $ is perpendicular component of torque. The constants of spring stiffness are $k_{t_{\parallel}}$ and $k_{t_{\perp}}$.

In addition, the energy of a bacterium from torsion springs is given by

\begin{widetext}
\begin{equation}
\label{eq:energy_torsion}
\begin{aligned}
E^{k}_{\tau}
&=
\frac{1}{2} k_{t\parallel}
\sum_{j=2}^{N-1}
\left(
\frac{
(X_{j+1}^k-X_j^k)\cdot(X_{j-1}^k-X_j^k)
}{
|X_{j+1}^k-X_j^k|
|X_{j-1}^k-X_j^k|
}
-\cos(\theta_0)
\right)^2
\\
&\quad+
\frac{1}{2} k_{t\perp}
\sum_{j=2}^{N-1}
\left(
\frac{
(X_{j+1}^k-X_j^k)\wedge(X_{j-1}^k-X_j^k)
}{
|X_{j+1}^k-X_j^k|
|X_{j-1}^k-X_j^k|
}
-\sin(\theta_0)
\right)^2.
\end{aligned}
\end{equation}
\end{widetext}

Finally, to obtain the force of parallel element $F^{\mathrm{torque}}_{{\parallel}}$ and perpendicular element $F^{\mathrm{torque}}_{\perp}$ from the torsion spring, we differentiate this energy by $X_j^k$. Note that, when we compute those forces, if the index $j$ is $j \notin \{1, 2, \ldots, N\}$, then the relevant terms vanish. In the current work, we use $k_{t\parallel}=k_{t\perp} =k_t$.

\subsubsection{Repulsion force}
During the colony formation, a single cell divides into two, thereafter continuing exponentially; eventually leading to a two-dimensional monolayer of rod-shaped cells. We limit the two-dimensional colony expansion to ten generations, based on available experimental insights \cite{you2018geometry, dhar2022selfregulation}. Beyond this, the monolayer initiates an out-of-plane transition, forming multi-layer, three-dimensional structures \cite{you2019monomultilayer, rani2024growing, shimaya2022tilt}, which are not within the context of the current study. As these bacteria grow and divide, they come into contact with each other and exert pressure on neighboring bacteria. To capture this mechanical interaction, we introduce a repulsive force in our model that emerges between adjacent bacteria upon contact, avoiding overlap. To calculate the repulsion force, we consider a total repulsion energy, $E_{\mathrm{rep}}$, which is given by

\begin{equation}
	E_{\mathrm{rep}} = \frac{1}{2}\sum^M_{k=1}\sum^M_{m\neq k}\sum^{N_k}_{j=1}\sum^{N_m}_{i=1}\phi\left(\frac{|X_j^k-X_i^m|}{2R}\right)
\end{equation}
with the following conditions.
\[
\phi(x) = 
\begin{cases} 
	{k_c} (x - 1)^2 & \text{if } x \leq 1 \\
	0 & \text{else}
\end{cases}
\]

Here, $2R$ is the diameter of a disk, and $N_k$, $N_m$ are the number of disks of each bacterial chain. The overlap between bacteria occurs when \( |X_j^k - X_i^m| \leq 2R \). In addition, the force $F^k_{\mathrm{rep},j}$ is calculated by taking the gradient of the energy with respect to $X_j^k$, then it is given by

\begin{equation}
\begin{aligned}
	F^k_{\mathrm{rep},j}=&-\nab_{X_j^k}E^k_{\mathrm{rep},j}&\\
    =&\sum_{m\neq k}\sum^{N_m}_{i} -\frac{k_c}{2R^2} \left( 1 - \frac{2R}{|X_{j}^k - X_{i}^m|} \right) (X_{j}^k - X_{i}^m)&
    \end{aligned}
\end{equation}

\subsubsection{Equation of Motion}
Finally, the motion of each disk is driven by the combined effects of all internal and external forces. Taking into account all forces, we write the overdamped equation of motion for disk $j$ of bacterium $k$ as

\begin{equation}
	\label{eq:EOM}
	\mu \dot{X}_j^k= F^k_{\mathrm{linear},j}+F^{\mathrm{torque},k}_{{\parallel},j}+F^{\mathrm{torque},k}_{{\perp},j}+F^k_{\mathrm{rep},j},
\end{equation}
where $\mu$ is the friction. 

\subsection{Modeling the growth of a bacterial colony}
\label{sec:growth_model}

\begin{figure}[!tbp]
\centering
\includegraphics[width=\columnwidth]{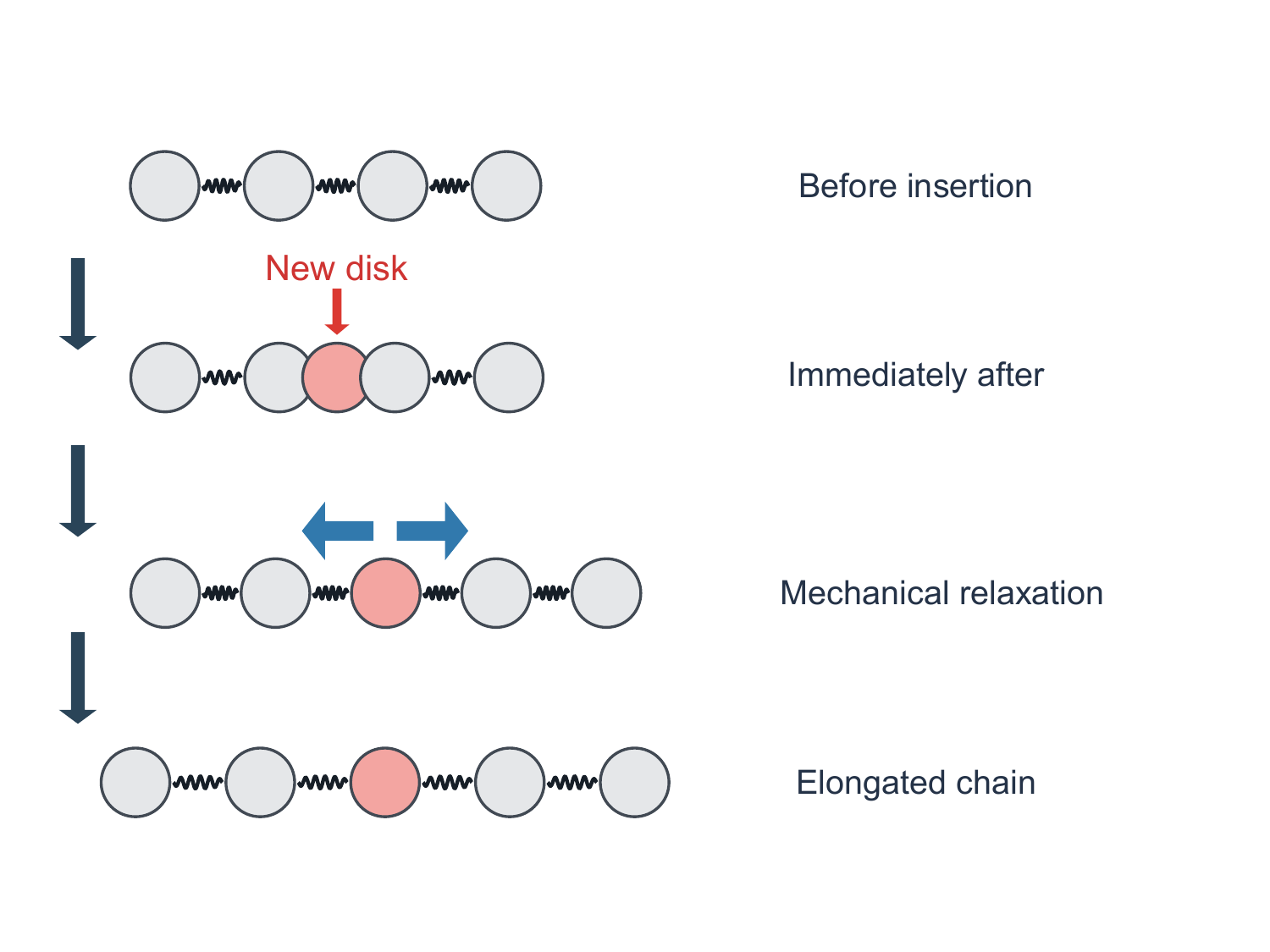}
\caption{
\textbf{Schematic depiction of bacterial elongation via disk insertion.}
A new disk is inserted between two adjacent disks, compressing the neighboring linear springs. The restoring forces push the disks apart, leading to bacterial elongation through mechanical relaxation.
}
\label{fig:growth_insertion}
\end{figure}

\subsubsection{From a single bacterium to bacterial colony}\label{sec:population_growth}

Experimental studies have demonstrated that individual bacterial growth follows exponential dynamics, with growth rates that depend on external factors necessary for cell growth. In this case, a bacterium of length with exponential growth is given by

\begin{eqnarray}
	\label{eq:theoretical_length}
	&&\frac{dL_{\rm th}}{dt}=gL_{\rm th}
\end{eqnarray}
Here, $L_{\rm th}$ is the theoretical length of bacteria, $g$ is the growth rate depending on each bacterium, and $N(t)$ is the number of disks in a bacterium. In theoretical computation, the length of a bacterium is given by

\begin{equation}
	\label{eq:theoretical_length_solution}
	L_{\rm th}=L_0e^{gt},
\end{equation}
where $L_0$ is the initial length. 

In our formulation so far, rod-shaped bacteria are represented as chains of disks connected by springs. To introduce the growth of a bacterium, we periodically insert a new disk between two adjacent disks in the chain. Once a disk is inserted, the distance between the newly added disk and each of its adjacent disks is initially smaller than the rest length of the spring. As a result, the springs’ restoring forces push the disks apart until they reach their rest lengths, causing the chain to elongate. By using this disk addition procedure, we model bacterial growth over time in a physiologically-relevant manner. In this process, the growth rate depends on the time interval for adding a new disk and the stiffness of the linear springs, because the relaxation time for each spring is determined by its stiffness. The disk insertion process and mechanical relaxation are illustrated in Fig.~\ref{fig:growth_insertion}.

Meanwhile, in terms of adding a new disk, we respect theoretical exponential growth \eqref{eq:theoretical_length_solution} by using a reasonable time interval for addition. We use a ceiling-based method (the “Ceil method”) to determine the time interval for adding a new disk. By taking the Ceiling function to $L_{\rm th}(t)$, we obtain how many disks a bacterium should contain at any given time. The number of disks is calculated by

\begin{equation}
	N(t) \;=\; \left\lceil \frac{\,L_{\mathrm{th}}(t) \;-\; 2R\,}{\,l\,} \right\rceil +1.
\end{equation}

\begin{figure}[!tbp]
\centering
\includegraphics[width=\columnwidth]{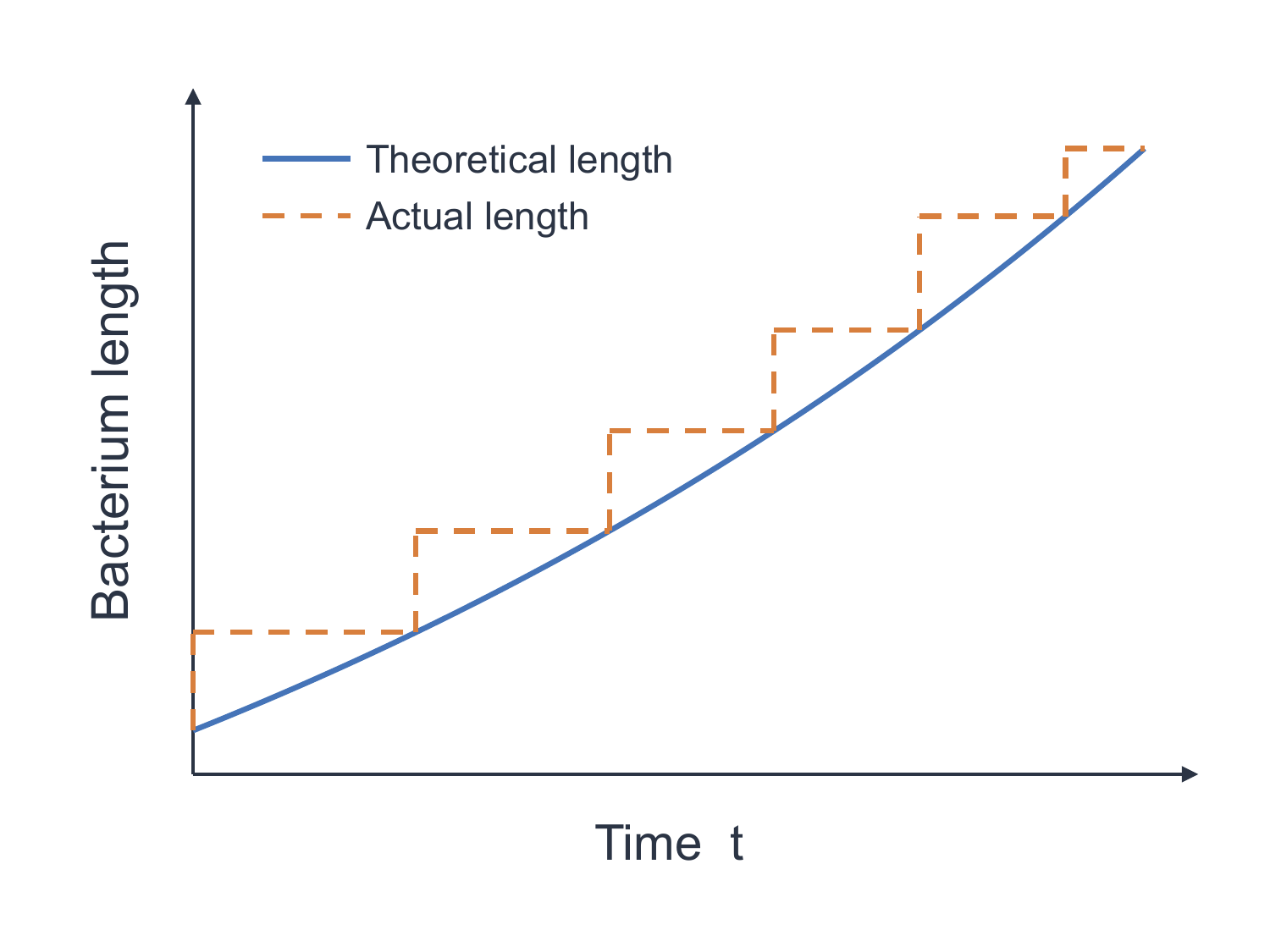}
\caption{
\textbf{Schematic illustration of bacterial length evolution.}
The theoretical bacterial length $L_{\mathrm{th}}(t)$ follows exponential growth (blue solid line), while the simulated bacterial length $L(t)$ increases in discrete steps due to disk insertion (orange dashed line).
}
\label{fig:growth_length}
\end{figure}

Whenever $N(t)$ increases by one, we insert a new disk into the chain. By following this procedure, our model takes into account the theoretical exponential growth of bacterial length. Figure \ref{fig:growth_length} presents the time evolution of bacterium length, which follows the theoretical exponential growth. This trajectory behavior depends on the linear spring stiffness. When a new disk is added, the linear springs are sufficiently stiff to allow the chain to relax almost immediately.

\subsubsection{The rules for bacterial division}

In order to capture the dynamics of bacterial division realistically, we carry out the following steps: When a bacterium reaches a specific length, the chain divides into two. In our simulations, the actual length $L(t)$ of a bacterium is defined as the sum of the distances between two adjacent disk centers plus twice the disk radius, $R$:

$$
L(t)=\sum_{j=1}^{N-1}\left|\mathbf{X}_{j+1}(t)-\mathbf{X}_j(t)\right|+2R.
$$

Once $L(t)$ exceeds the threshold division length, $L_{\mathrm{d}}$, the chain is considered to have reached its division length. If $N$ be the number of disks in the bacterium, at the moment of bacterial division, the chain is split into two parts if $N$ is even, and the resulting number of disks is $N/2$ each. If $N$ is odd, then one part has $(N-1)/2$ disks, and the other part, $(N+1)/2$ disks.  After division, each daughter chain is treated as a new, independent bacterium. It continues to grow by the disk-addition process described above, and will eventually undergo its own division once its length again exceeds $L_{\mathrm{d}}$. By using this division rule, the life cycle of each rod-shaped bacterium (growth and subsequent division) is consistently captured.

\subsection{Definition of colony stage in terms of generations}
\label{sec:colony_generation}

To compare colonies at the same stage of growth, we define the generation number from the total colony length rather than from the simulation time. At each time step, $t$, the total colony length is defined as
\[
L_{\mathrm{tot}}(t)=\sum_k \ell_k(t),
\]
where $\ell_k(t)$ is the length of bacterium $k$ in the colony.

We assume that $L_{\mathrm{tot}}(t)$ grows approximately exponentially and write
\[
L_{\mathrm{tot}}(t) \sim e^{g_{\mathrm{eff}} t},
\]
where $g_{\mathrm{eff}}$ is an effective growth rate. 
We then define the effective doubling time by
\begin{equation}
\label{eq:generation}
\tau=\frac{\log 2}{g_{\mathrm{eff}}},
\end{equation}
and use this quantity to assign the generation.
Equivalently, the colony generation is given by
\[
G(t)=\frac{\log \!\left(L_{\mathrm{tot}}(t)/L_{\mathrm{tot}}(0)\right)}{\log 2},
\]
so that a state at time $t \approx 3\tau$ is called the 3rd generation, and similarly for the 6th and 10th generations.
Although the same nominal growth rule is used in all simulations, the actual colony growth is slightly affected by bacterial stiffness.
For this reason, we recalculate the effective growth rate from the simulation results and use the corresponding mean effective value when defining the generation.

\section{Results}

We hypothesize that cellular bending stiffness regulates the conversion of growth-induced mechanical frustration into collective orientational disorder, thereby controlling both the abundance of topological defects and the spatial organization of the nematic microdomains. To test this hypothesis, we characterize the evolution of topological defect statistics throughout colony expansion, quantify the dependence of defect density on the bending stiffness, and examine the size distributions and characteristic areas of nematic microdomains. We finally employ Betti-number analysis to investigate how cellular deformability influences the connectivity and topology of the low-nematic-order regions. Our results reveal that softer cells generate higher defect densities, with the final-state defect density following an approximate power-law dependence on bending stiffness, \(\rho_{\mathrm{d}} \sim k_t^{-0.455}\). In contrast, the characteristic nematic microdomain area increases with bending stiffness, while the corresponding domain-area distributions exhibit an approximately exponential tail. The topological characterization further demonstrates that bending stiffness systematically modifies the fragmentation and connectivity of low-order regions, revealing differences in collective organization that cannot be captured by defect counting alone.

\begin{figure*}[!t]

\centering
\setlength{\tabcolsep}{2pt}
\begin{minipage}[c]{0.98\textwidth}
\centering
\begin{tabular}{@{}lcccc@{}}
\textbf{A} & \textbf{$t=0$} & \textbf{$3\tau$} & \textbf{$6\tau$} & \textbf{$10\tau$} \\[3pt]
\textbf{$k_t=500$}
& \includegraphics[width=0.165\textwidth]{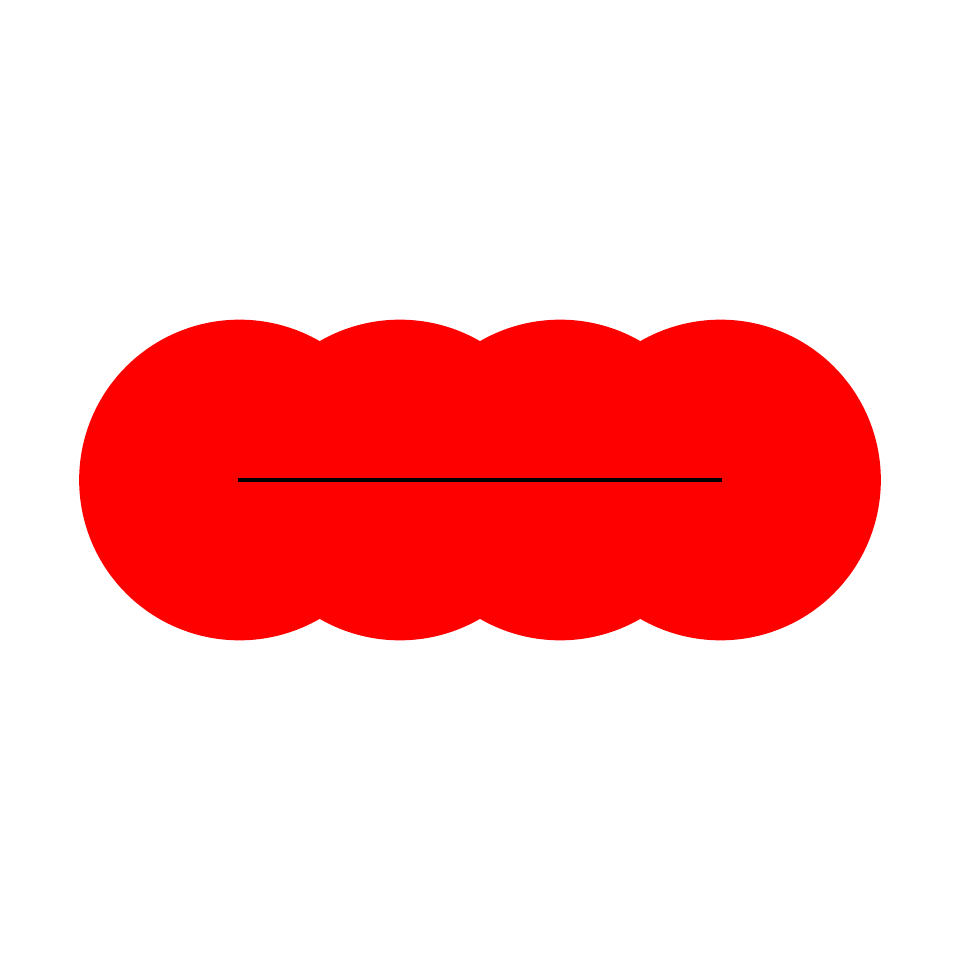}
& \includegraphics[width=0.165\textwidth]{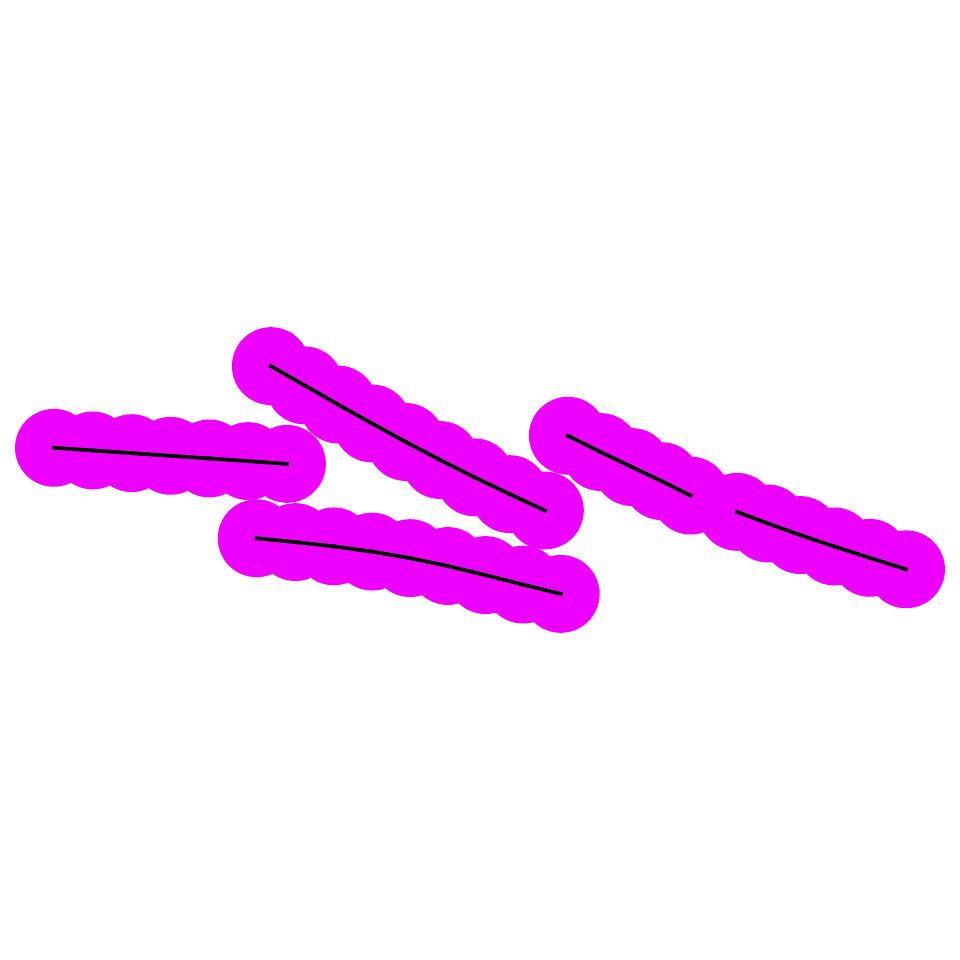}
& \includegraphics[width=0.165\textwidth]{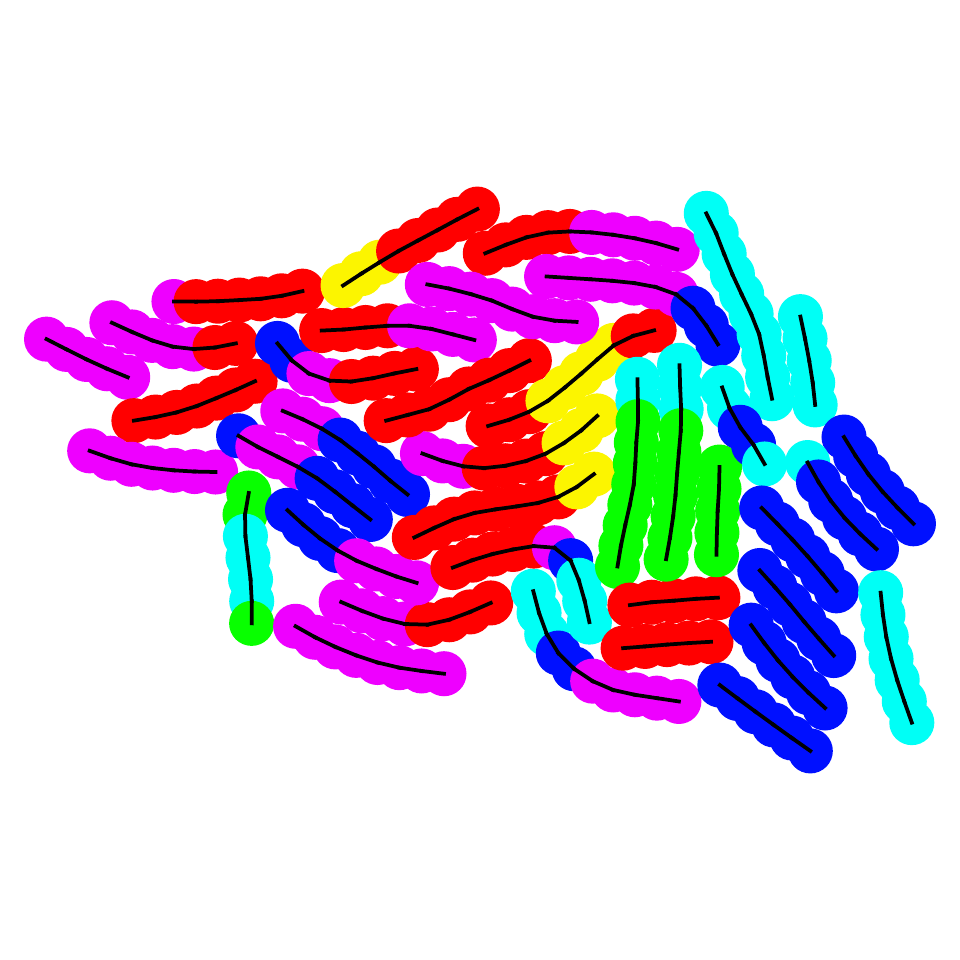}
& \includegraphics[width=0.165\textwidth]{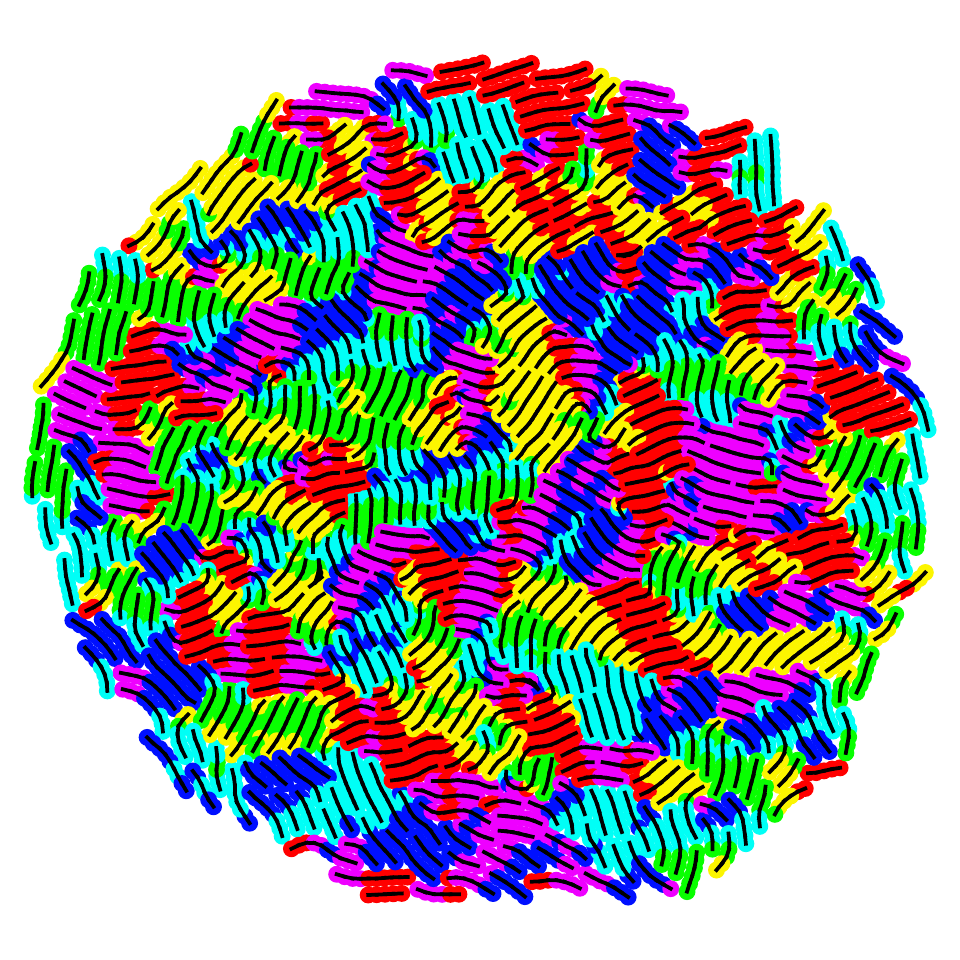} \\[3pt]
\textbf{$k_t=8000$}
& \includegraphics[width=0.165\textwidth]{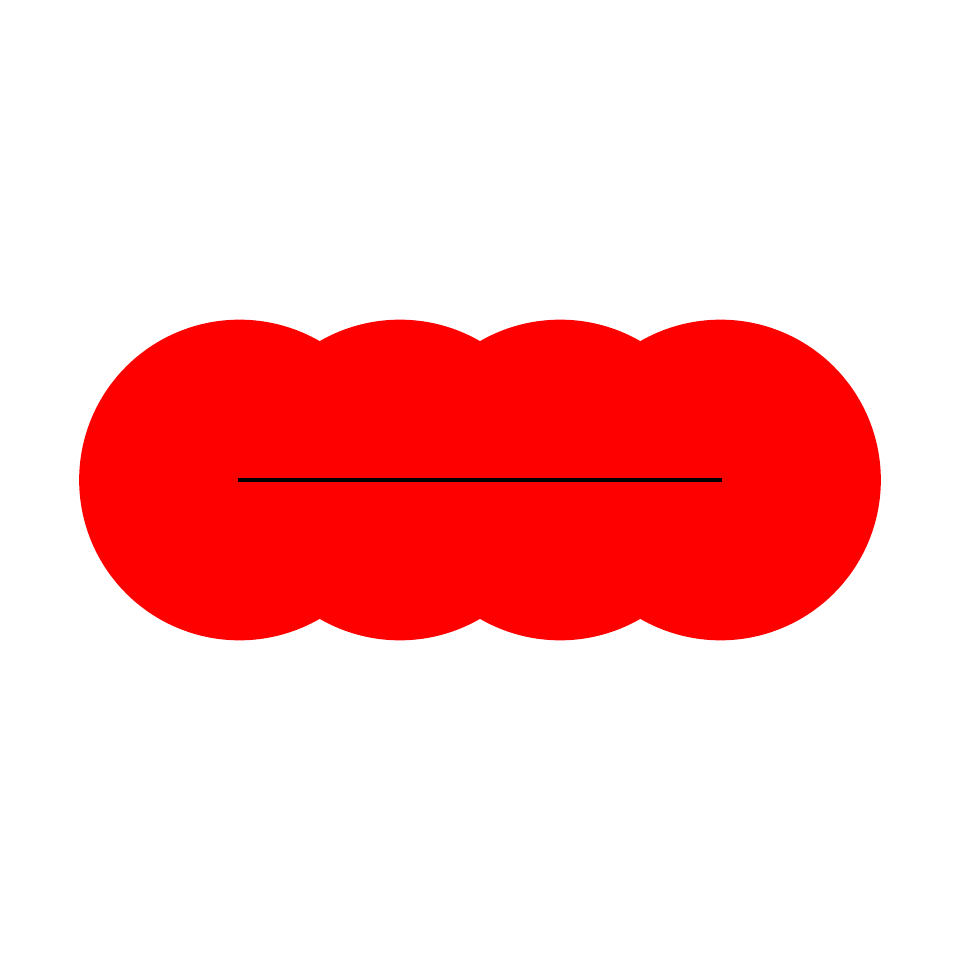}
& \includegraphics[width=0.165\textwidth]{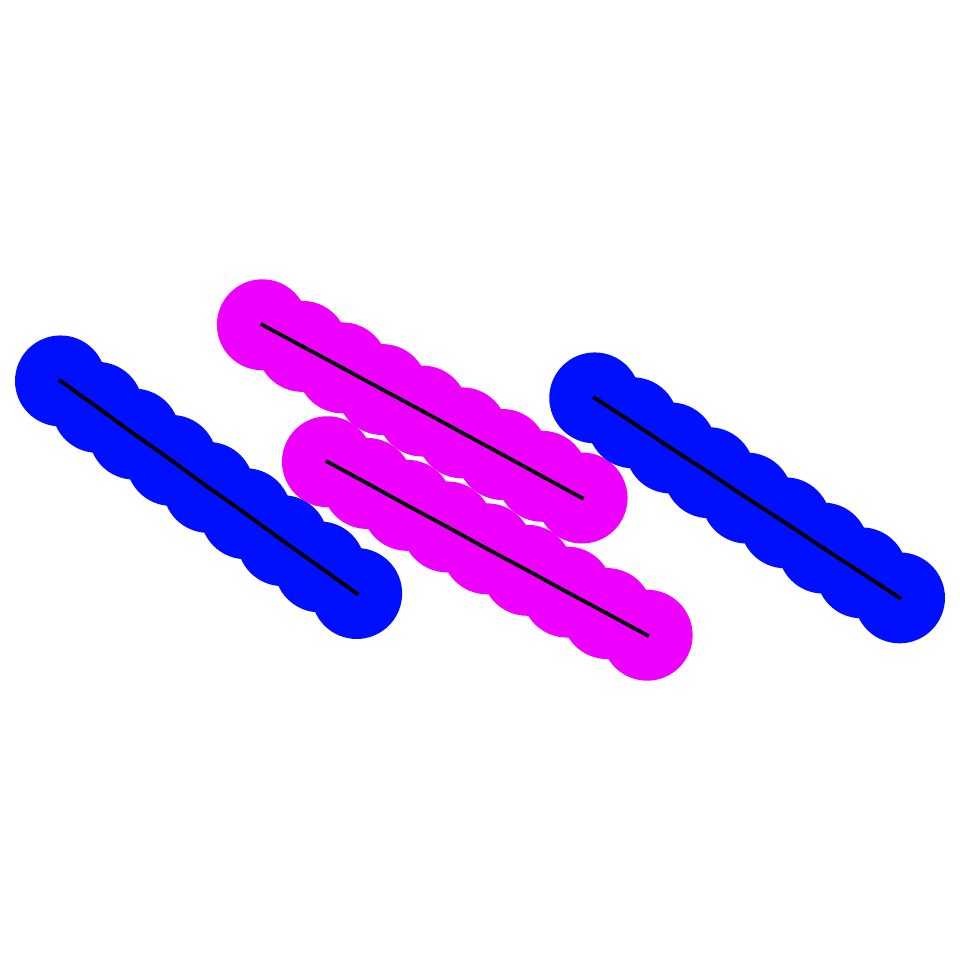}
& \includegraphics[width=0.165\textwidth]{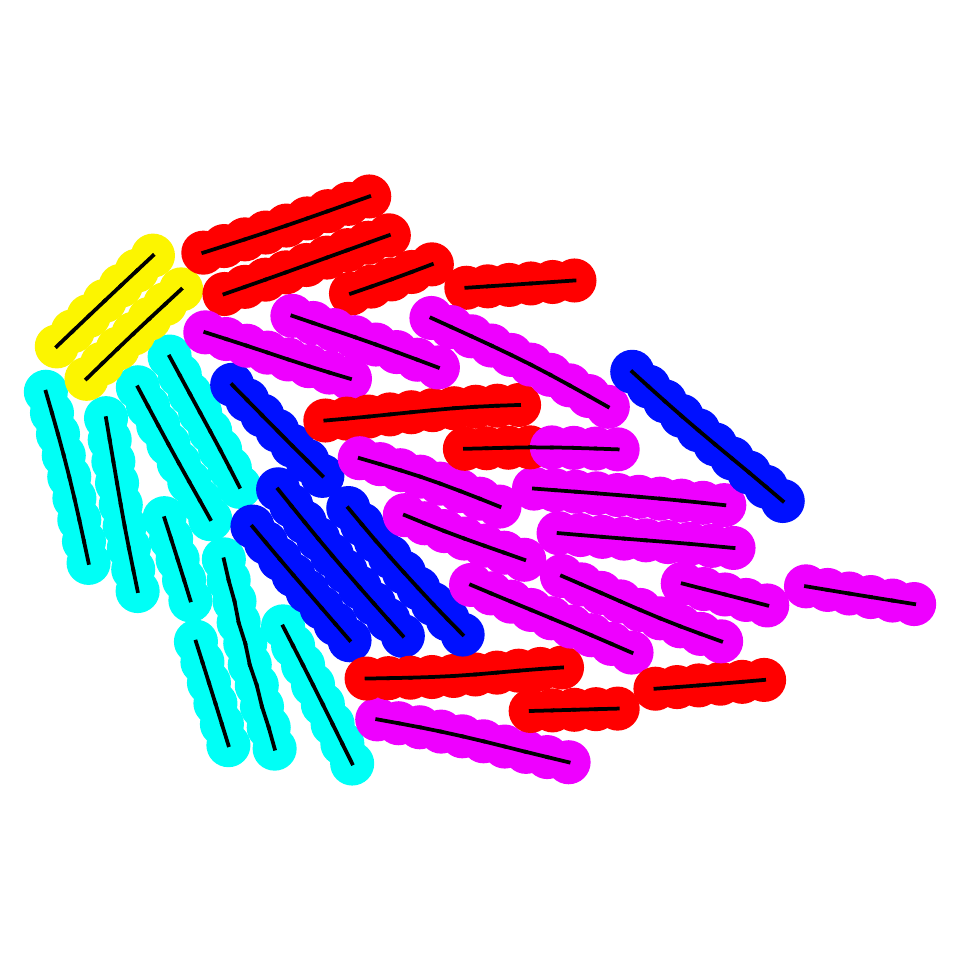}
& \includegraphics[width=0.165\textwidth]{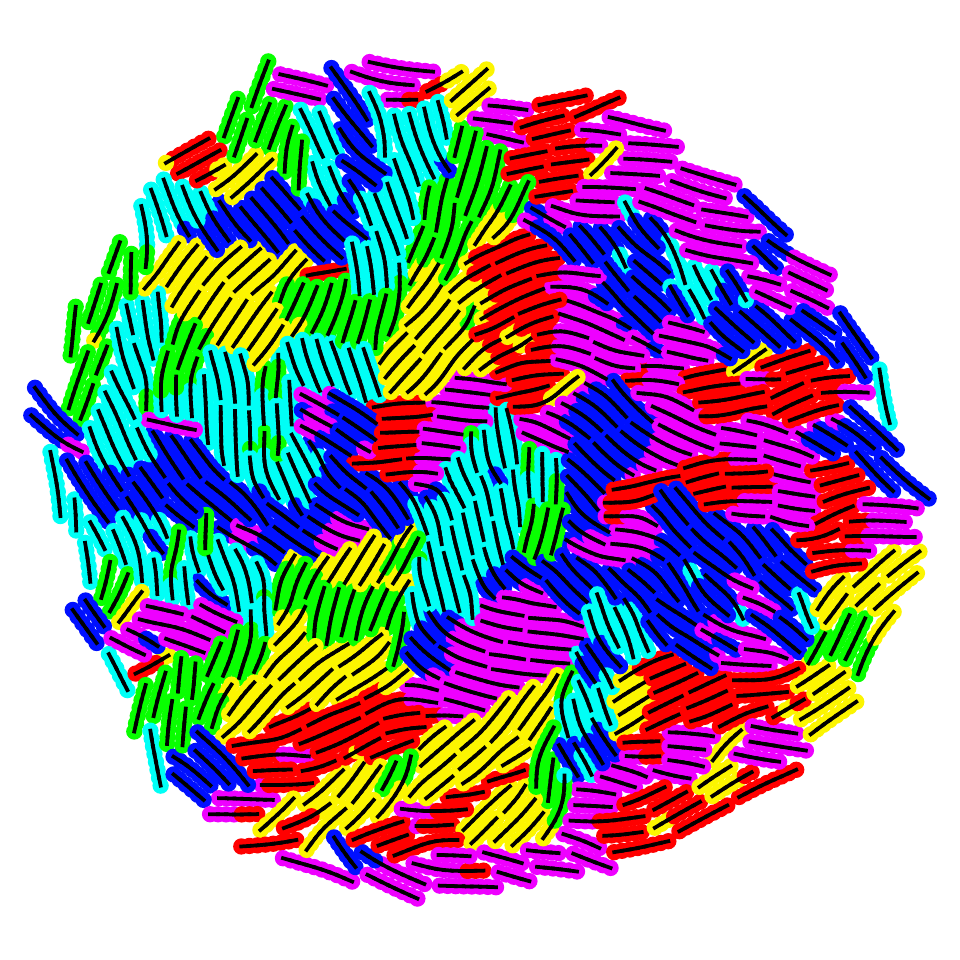}
\end{tabular}
\end{minipage}
\par\vspace{0.1em}
\begin{minipage}[c]{0.42\textwidth}
\centering
\panelimage{B}{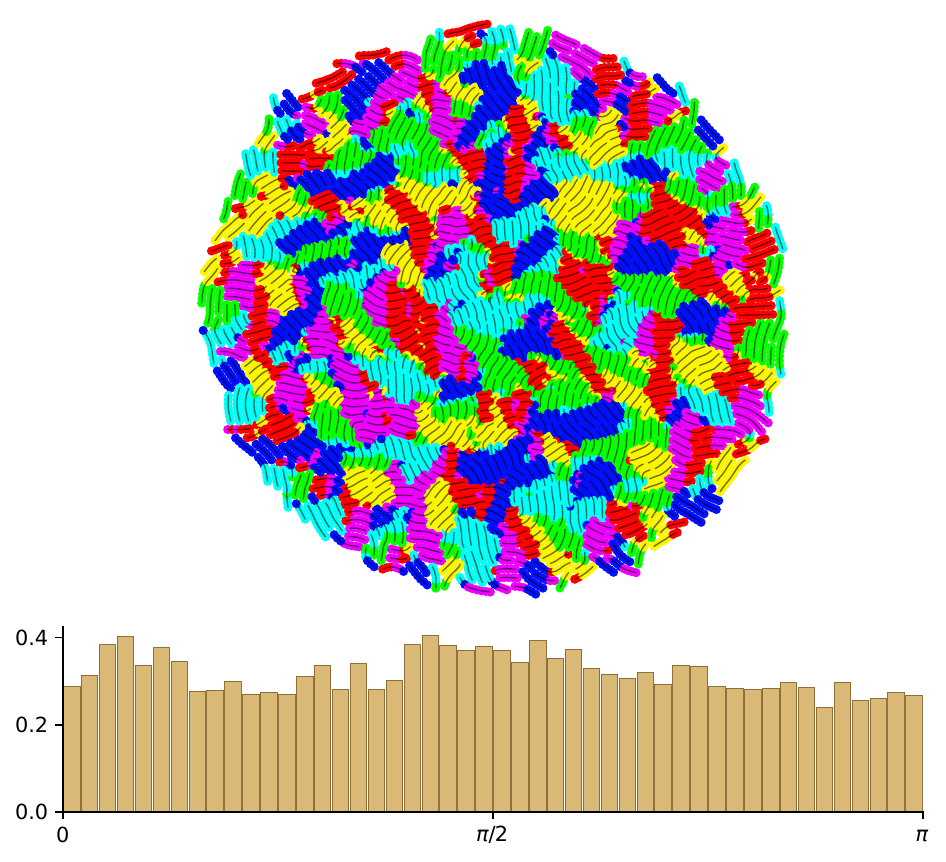}
\end{minipage}%
\hfill
\begin{minipage}[c]{0.14\textwidth}
\centering
\resizebox{\linewidth}{!}{\orientationwheel}
\end{minipage}%
\hfill
\begin{minipage}[c]{0.42\textwidth}
\centering
\panelimage{C}{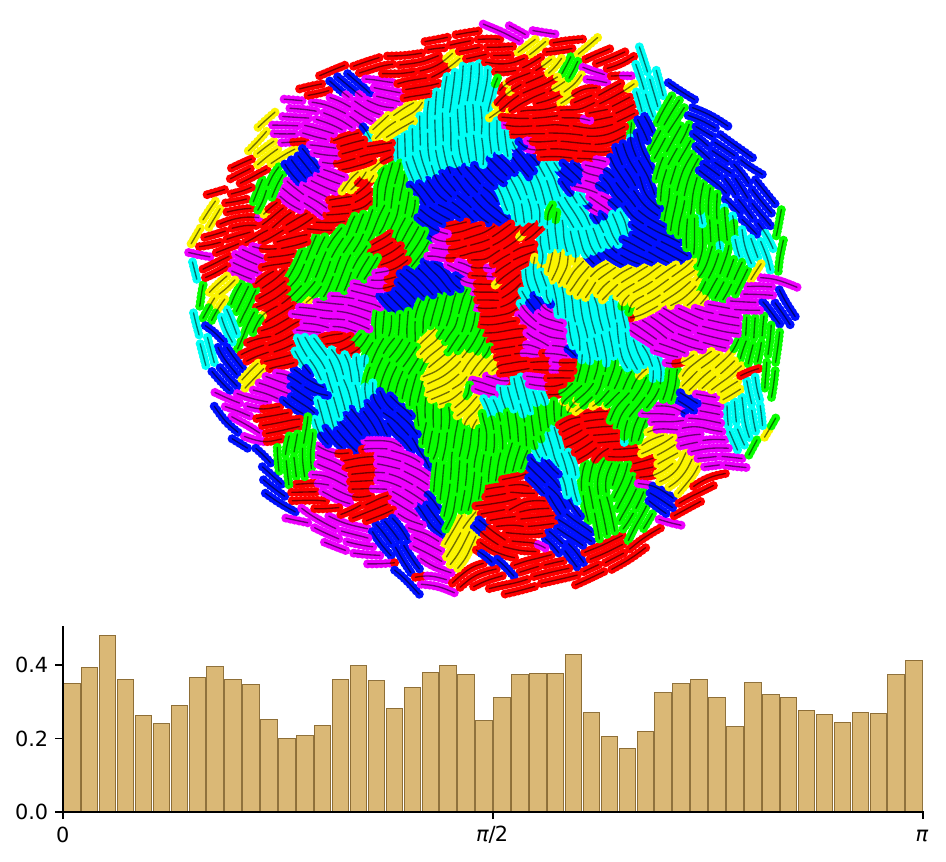}
\end{minipage}
\vspace{0.2em}

\caption{\textbf{Representative snapshots of a growing bacterial colony together with the orientational distributions comparing deformable and stiff bacteria.}
(\textbf{A}) Snapshots of colony growth for deformable bacteria ($k_t=500$), and stiff bacteria ($k_t=8000$), during the initial state ($t =0$), the 3$^{rd}$ generation ($3\tau$), the 6$^{th}$ generation ($6\tau$), and the 10$^{th}$ generation ($10\tau$), where $\tau$ denotes the effective colony doubling time as defined in Eq.~\eqref{eq:generation}.
Cells are colored according to their orientation angle $\theta\in[0,\pi]$, with colors assigned in intervals of width $\pi/6$.
Final-state colony snapshots with the corresponding orientation-angle histograms: (\textbf{B}) $k_t=500$ and (\textbf{C}) $k_t=8000$.
The histograms show the distributions of cell orientations in $[0,\pi]$ range. The orientation color wheel shows the six discrete color intervals repeated every $\pi$, reflecting the nematic symmetry $\theta\equiv\theta+\pi$.}
\label{fig:colony_growth_comparison}
\label{fig:finalstate_orientation_histograms}
\end{figure*}


\subsection{Orientational distribution of bacteria in an expanding colony}

We first study how cellular deformability affects the orientational organization as the colony expands in size. As a first step, shown in Fig.~\ref{fig:colony_growth_comparison}, we present representative snapshots of the growing colonies at different time points: the initial state, the 3$^{rd}$, 6$^{th}$, and 10$^{th}$ generations, to compare between the deformable case ($k_t=500$) and the stiff case ($k_t=8000$). Each bacterium is colored according to its local orientation angle, which is defined in the range, $\theta\in[0,\pi]$. for each pair of neighboring disks, with colors assigned in intervals of $\pi/6$.

For a direct comparison of the orientational distributions, we present the colonies during their late stages (10$^{th}$ generation), together with the corresponding orientation-angle histograms for the deformable case ($k_t=500$), relative to the stiff counterpart ($k_t=8000$). In Figs.~\ref{fig:finalstate_orientation_histograms}B and C, the colony snapshots are colored by the bacterial orientation angle, while the histograms show the distribution of orientations in $[0,\pi]$. As captured in the histograms, the distribution is smoother, more homogeneous at the colony-scale, when the bacterial cells are deformable. In contrast, in a colony formed by hard bacteria, the orientational distribution shows local peaks, indicating higher heterogeneity due to regions of local alignment. This comparison is consistent with the idea that softer bacteria bend more easily, and therefore develop a more disordered orientational structure over time.

\subsection{Distribution of nematic micro-domain areas}

\begin{figure*}[!t]
\centering


\begin{subfigure}[t]{0.32\linewidth}
    \centering
    \phantomsubcaption

    \panelimage{A}{
      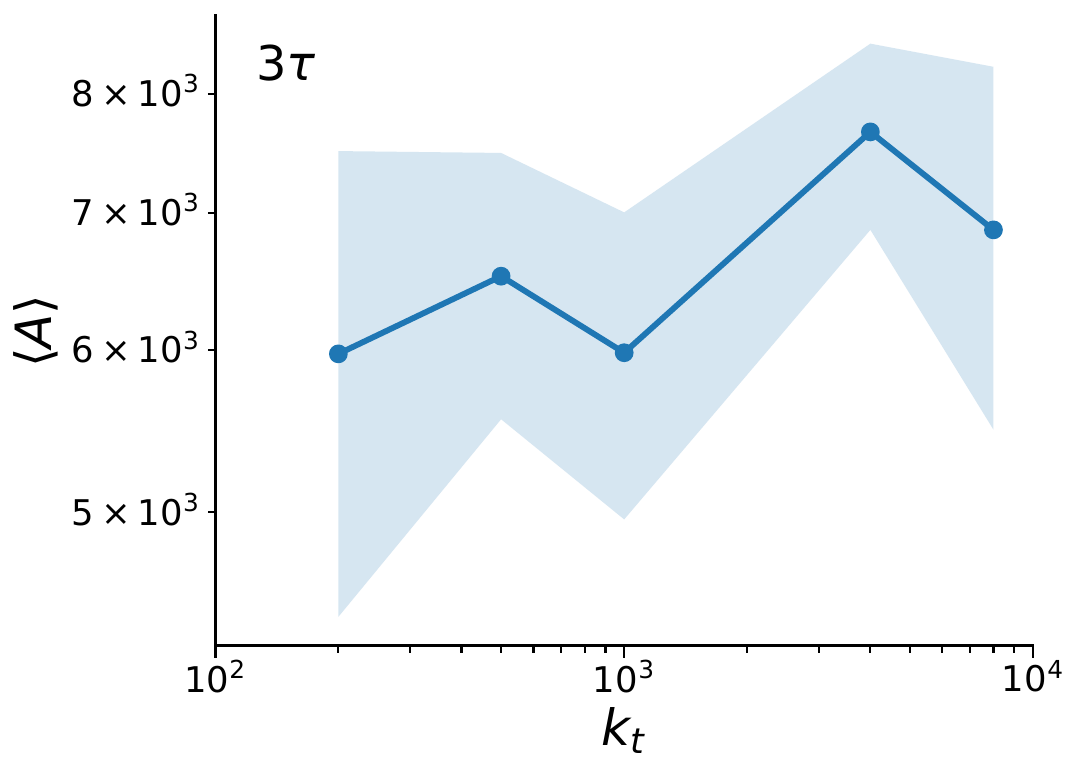
    }
\end{subfigure}
\hfill
\begin{subfigure}[t]{0.32\linewidth}
    \centering
    \phantomsubcaption

    \panelimage{B}{
      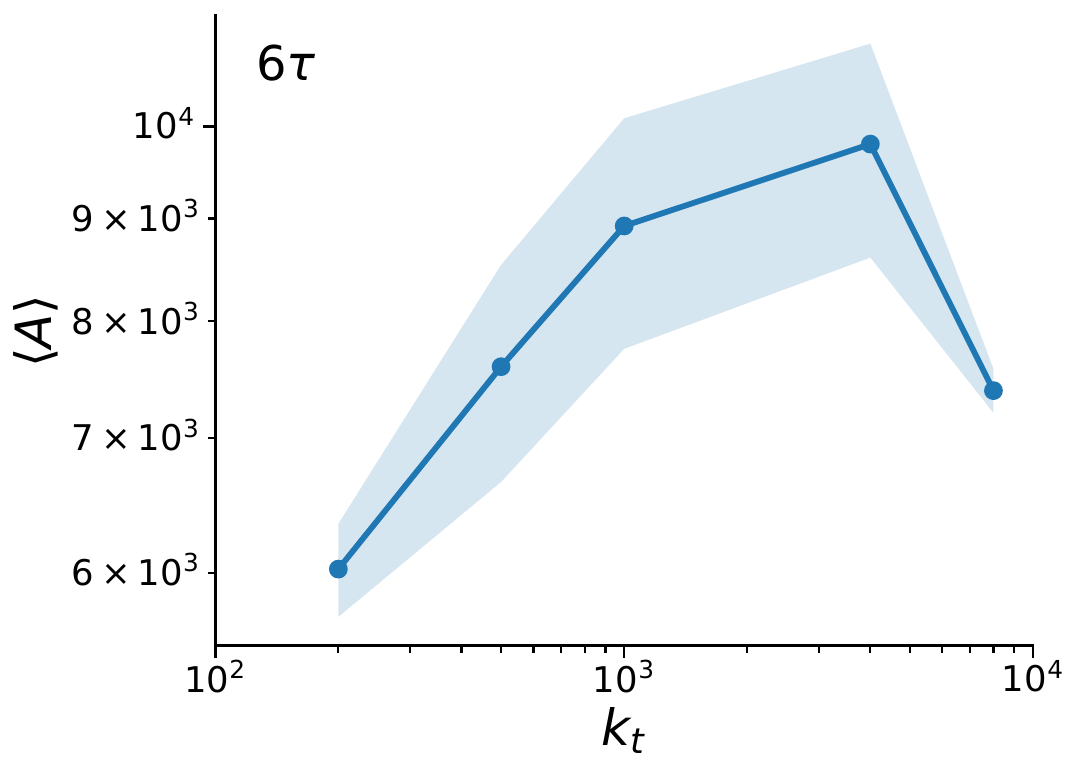
    }
\end{subfigure}
\hfill
\begin{subfigure}[t]{0.32\linewidth}
    \centering
    \phantomsubcaption

    \panelimage{C}{
      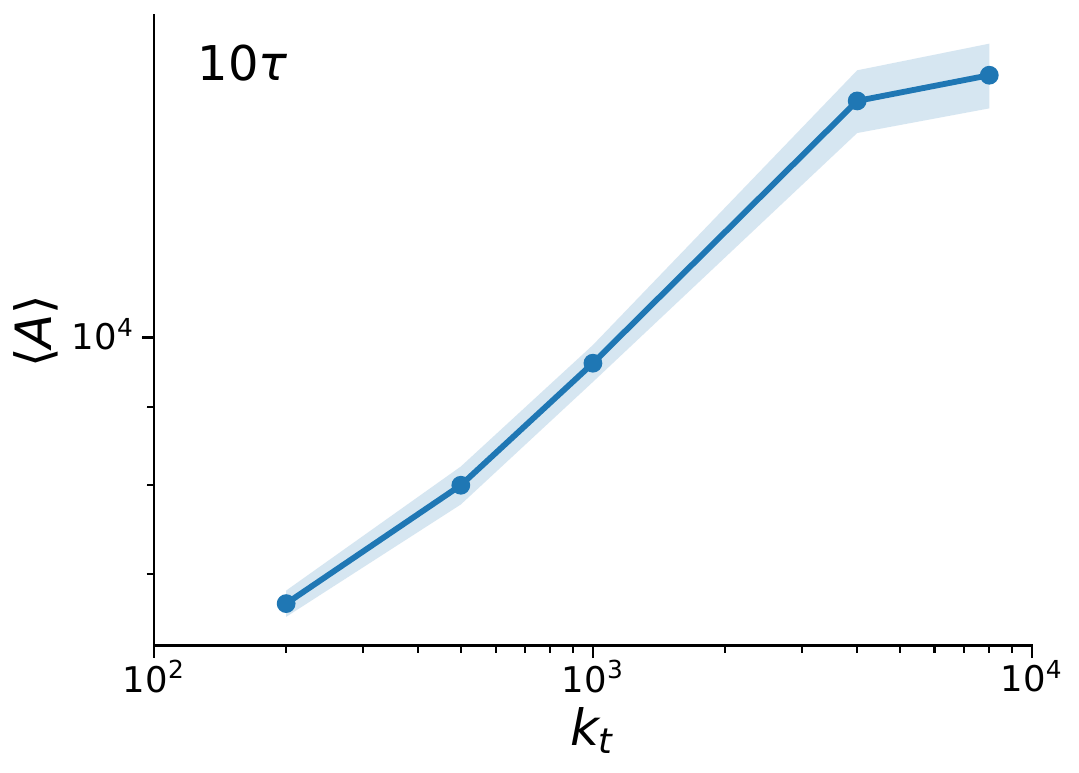
    }
\end{subfigure}

\vspace{0.8em}


\begin{subfigure}[t]{0.40\linewidth}
    \centering
    \phantomsubcaption

    \panelimage{D}{
      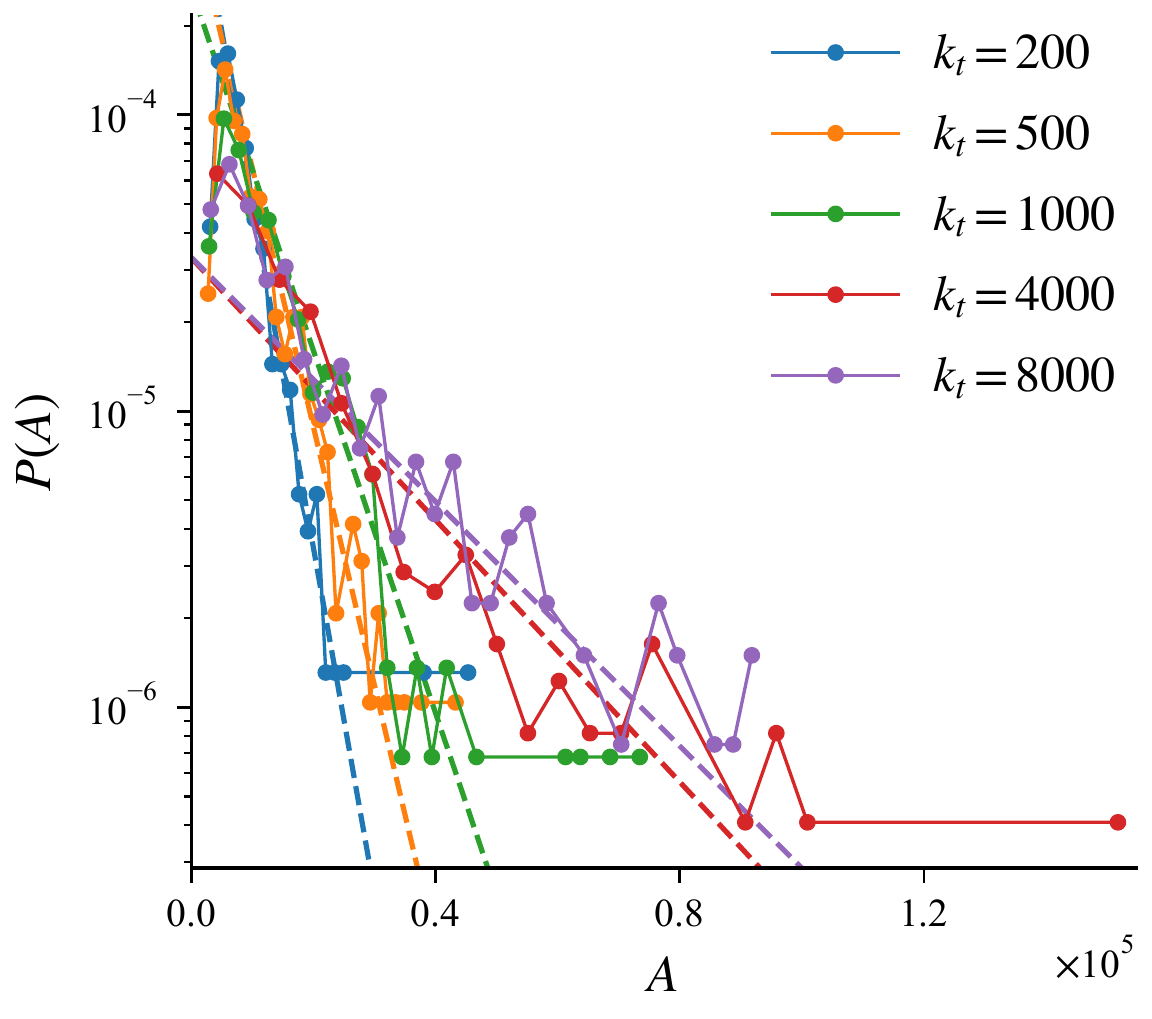
    }
\end{subfigure}
\hspace{0.06\linewidth}
\begin{subfigure}[t]{0.40\linewidth}
    \centering
    \phantomsubcaption

    \panelimage{E}{
      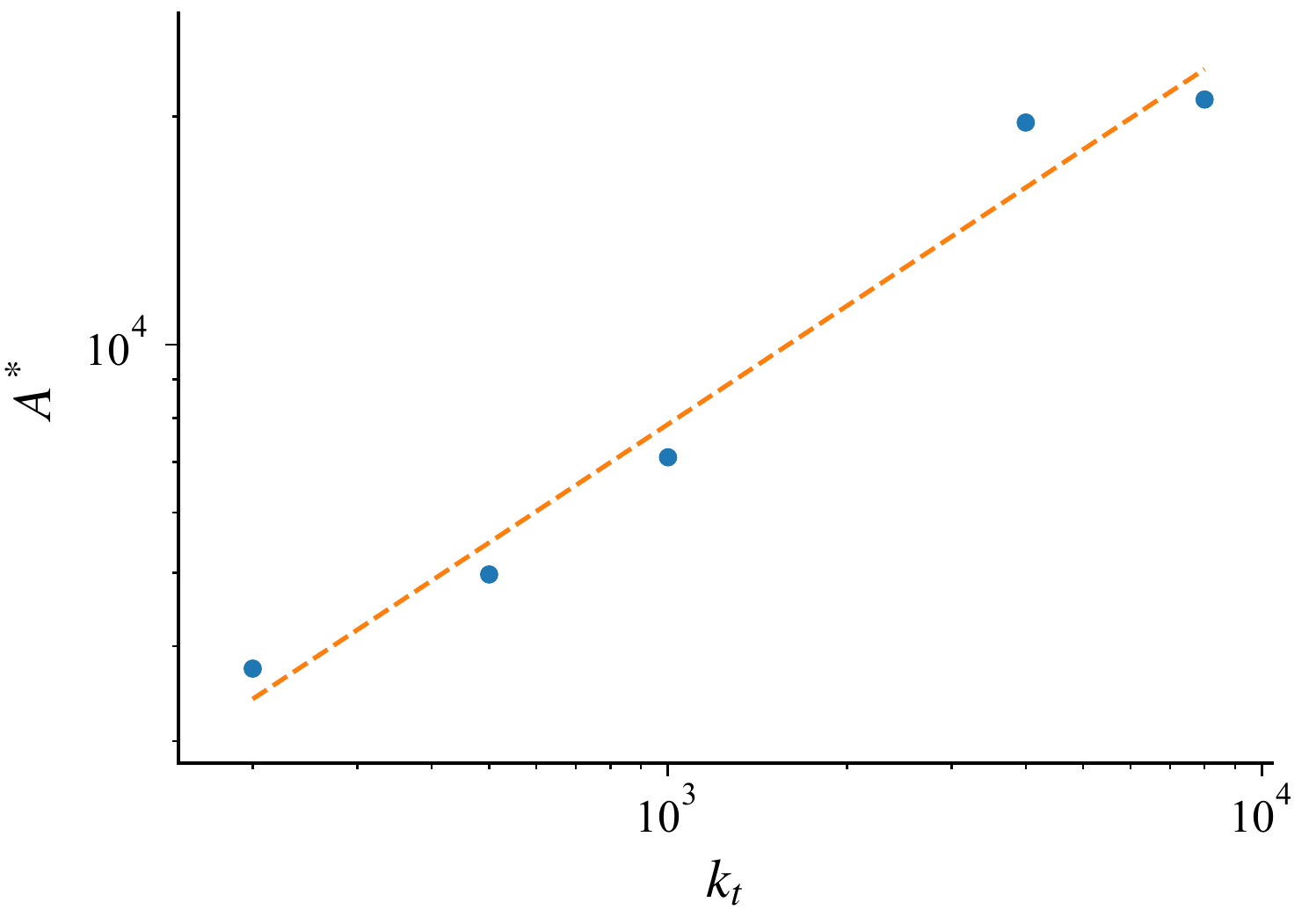
    }
\end{subfigure}

\caption{\textbf{Dependence of the micro-domain size and domain-area statistics on the bacterial bending stiffness, $k_t$.} (\textbf{A})--(\textbf{C}) Mean domain area, $\langle A\rangle$, as a function of the cellular stiffness, $k_t$, plotted on a log-log map, for the 3$^{rd}$ ($3\tau$), the 6$^{th}$ ($6\tau$), and the 10$^{th}$ generations ($10\tau$), respectively. Here $\tau$ denotes the effective colony doubling time defined in \eqref{eq:generation}. For all panels, we use $k_t=200$, $500$, $1000$, $4000$, and $8000$. (\textbf{D}) Final state ($10\tau$) domain area distribution $P(A)$ spanning different values of $k_t$, together with the exponential tail fitting of the form $P(A)\sim\exp(-A/A^*)$. (\textbf{E}) Characteristic domain area $A^*$ obtained from the exponential tail fits in (\textbf{D}), plotted as a function of $k_t$ on log-log axes, with a power-law fit. The power-law fit $y=ax^b$ is given by $A^* = 220 k_t^{0.52}$.}
\label{fig:domain_size_scaling}
\end{figure*}

Having established that cell-level deformability affects the colony-scale orientational organization, we examine how the mean domain area $\langle A\rangle$ during the colony expansion varies with the bending stiffness, $k_t$, of the cells. As shown in Figs.~\ref{fig:domain_size_scaling}A, B, and C, the mean domain size tends to increase with $k_t$ for all generations considered in this work. This tendency becomes clearer as the generation number increases. At the 3$^{rd}$ generation, the dependence of $\langle A\rangle$ on $k_t$ is relatively weak, with the data exhibiting larger fluctuations. However, as the colony expands further, the dependence becomes clearer: By the 6$^{th}$ generation, the increasing trend is distinctly visible, wherein the stiffest cells ($k_t=8000$) show a lower mean local domain size. As the colony increases further, e.g., in the 10$^{th}$ generation, a clear dependence of the $\langle A\rangle$ on $k_t$ emerges. We observe a near-linear dependence on the log-log scale, indicating that the mean domain area follows an approximately power-law dependence on the cellular stiffness, $k_t$. Consequently, the effect of the bacterial stiffness on the nematic micro-domain size becomes more pronounced as the colony expands, with larger $k_t$ resulting in larger mean domain sizes.

In addition to the dependence of $\langle A\rangle$ on $k_t$, we compare the domain-area distribution, $P(A)$, at the final state, i.e., the 10$^{th}$ generation. As shown in Fig.~\ref{fig:domain_size_scaling}D, we present $P(A)$ as a function of the domain area $A$ for different values of $k_t$. The corresponding frequency histograms of the domain areas before
normalization are shown in Fig.~\ref{fig:supp_Ahist_all}. In Fig.~\ref{fig:domain_size_scaling}D, the solid curves represent the domain-area distributions for each $k_t$, while the dashed lines show exponential fits to their tails. The exponential form well describes the tails, $P(A)\sim \exp(-A/A^*)$, for all values of $k_t$. The individual domain-area distributions and their exponential tail fits are shown in Fig.~\ref{fig:PA_expfit_tail_all_supp}. To quantify how the characteristic domain scale depends on bacterial stiffness, we plot the characteristic area, $A^*$, obtained from these exponential fits as a function of $k_t$ in Fig.~\ref{fig:domain_size_scaling}E. The markers represent the values of $A^*$ extracted from the fits in  Fig.~\ref{fig:domain_size_scaling}D, while the dashed line represents a power-law fit. The characteristic area follows $A^*\sim k_t^{0.52}$, approximately matching a square-root dependence, $A^*\sim k_t^{1/2}$, indicating that stiffer bacteria form larger characteristic domains.

\subsection{Topological defects}

As a first step to count the topological defects, we construct a coarse-grained nematic orientation field from the bacterial configurations. Each bacterium is represented as a chain of disks, and the local orientation is defined from the segments connecting neighboring disks. For each grid cell, we average $\cos(2\phi)$ and $\sin(2\phi)$ over the segment orientations, $\phi$. From these averaged fields, we obtain the local director angle, $\Phi$, and the local orientational order

\begin{equation}
\label{eq:S_R}
S_R=\langle \cos(2\phi)\rangle^2+\langle \sin(2\phi)\rangle^2.
\end{equation}

Grid points with low $S_R$ are taken as defect candidates. For each candidate, we then calculate the rotation of the doubled angle, $2\Phi$, around the surrounding grid points and determine the corresponding topological charge. If the charge is close to $+1/2$ or $-1/2$, the point is identified as a defect. The total number of defects is thereby defined as the sum of the numbers of $+1/2$ and $-1/2$ defects. 

\begin{figure*}[!t]
\centering

\begin{subfigure}[t]{0.48\linewidth}
    \centering
    \phantomsubcaption
    \label{fig:number_of_bacteria_vs_generation_log}

    \panelimage{A}{
      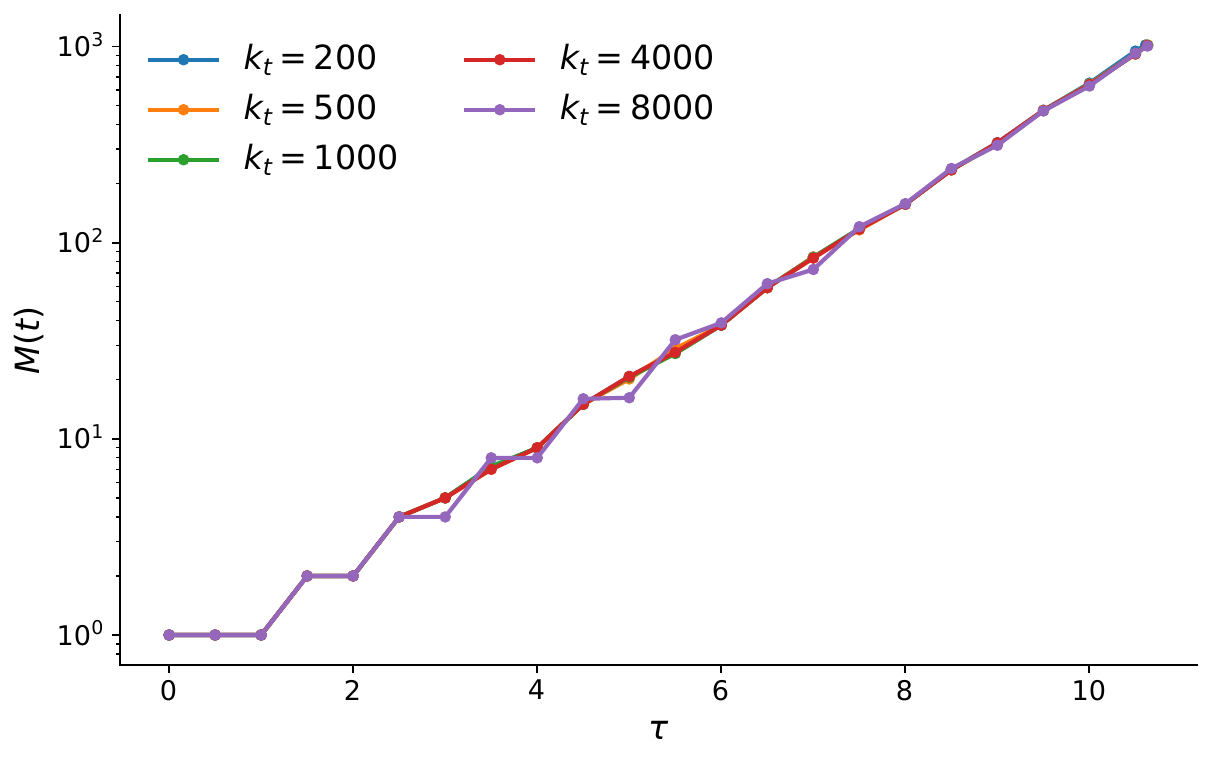
    }
\end{subfigure}
\hfill
\begin{subfigure}[t]{0.48\linewidth}
    \centering
    \phantomsubcaption
    \label{fig:total_defects_vs_generation}

    \panelimage{B}{
      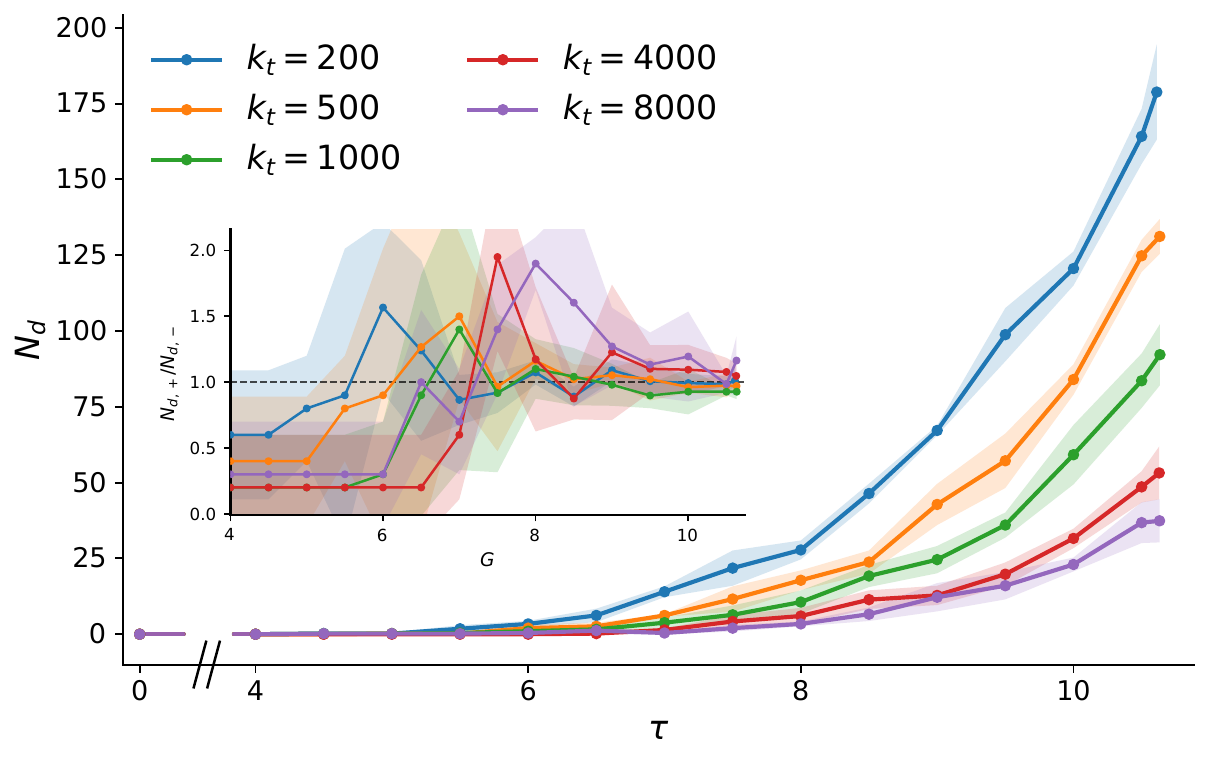
    }
\end{subfigure}

\vspace{0.5em}

\begin{subfigure}[t]{0.48\linewidth}
    \centering
    \phantomsubcaption
    \label{fig:positive_defects_vs_generation}

    \panelimage{C}{
      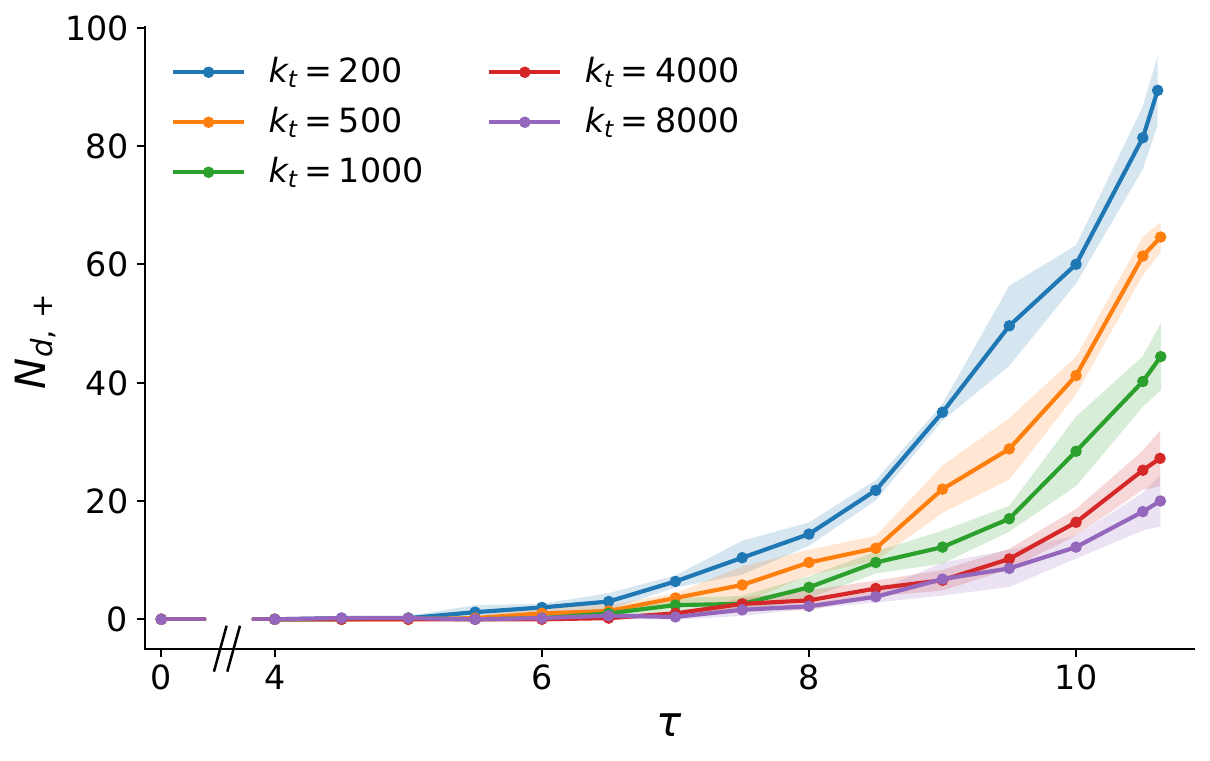
    }
\end{subfigure}
\hfill
\begin{subfigure}[t]{0.48\linewidth}
    \centering
    \phantomsubcaption
    \label{fig:negative_defects_vs_generation}

    \panelimage{D}{
      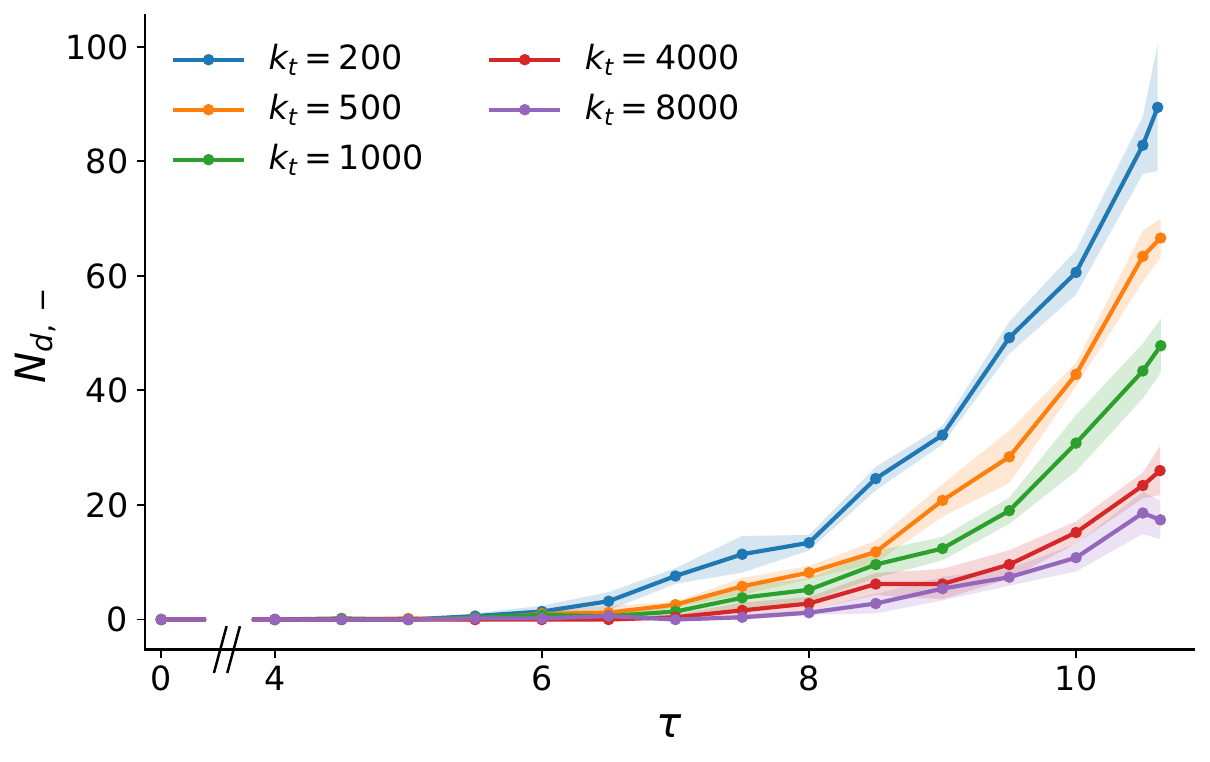
    }
\end{subfigure}
\caption{\textbf{Time evolution of the topological defects with respect to topological charges.}
(\textbf{A}) Number of bacteria as a function of colony generation for different stiffness values $k_t$, shown on a logarithmic scale.
(\textbf{B}) Total number of defects as a function of colony generation for different stiffness values $k_t$. Additionally, we insert a plot of the defect ratio $N_{d,+}/N_{d,-}$.
(\textbf{C}) Number of $+1/2$ defects ($N_{d,+}$) as a function of colony generation for different stiffness values $k_t$.
(\textbf{D}) Number of $-1/2$ defects ($N_{d,-}$) as a function of colony generation for different stiffness values $k_t$.
 The horizontal axes represent time in units of the effective
colony doubling time $\tau$, defined in Eq.~\eqref{eq:generation}.}
\label{fig:defects_and_bacteria}
\end{figure*}

As shown in Fig.~\ref{fig:defects_and_bacteria}A and B, we estimate the dependence of the topological defects on the number of bacteria (indicated as the generation number, $\tau$), using a log-scale. The linear dependence indicates an exponential growth of the cell number as time passes. In the case of soft, deformable bacteria, we observe a larger number of defects. Since soft bacteria bend more easily, their orientations are more readily distorted, leading to a wider range of local directions than in the case of hard bacteria. This agrees well with our results on the size of the nematic micro-domains. As the topological defects typically form at the intersection of nematic micro-domains, a larger number of micro-domains (for soft cells) results in a larger number of topological defects. We further separate the defects according to their topological charge. As shown in Figs.~\ref{fig:defects_and_bacteria}C and \ref{fig:defects_and_bacteria}D, both $+1/2$ and $-1/2$ defect populations show similar dependence on $k_t$, with softer colonies containing larger numbers of both defect charges. We do not see any observable trend in the ratio $N_{d,+}/N_{d,-}$ as a function of bacterial stiffness (see inset, Fig.~\ref{fig:defects_and_bacteria}B).

\begin{figure*}[!t]
\centering

\begin{subfigure}[t]{0.49\linewidth}
    \centering
    \phantomsubcaption
    \label{fig:defects_density_vs_generation}

    \panelimage{A}{
      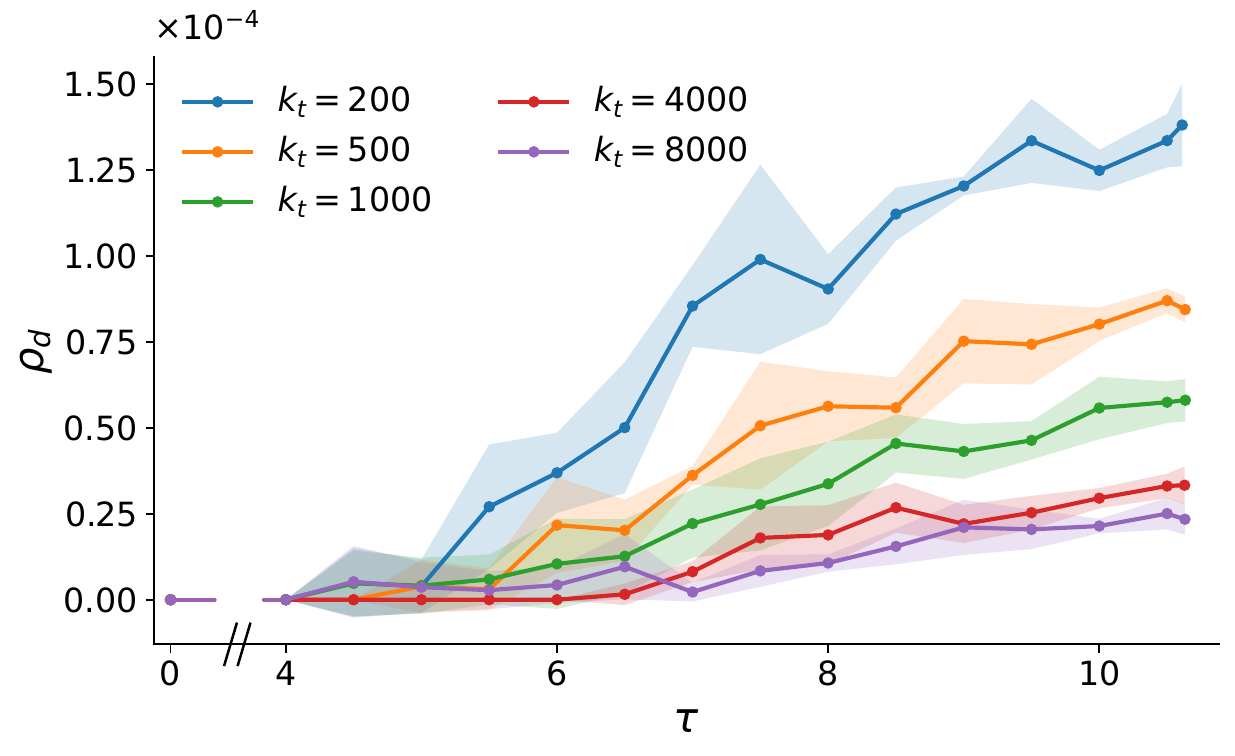
    }
\end{subfigure}
\hfill
\begin{subfigure}[t]{0.49\linewidth}
    \centering
    \phantomsubcaption
    \label{fig:positive_defects_density_vs_generation}

    \panelimage{B}{
      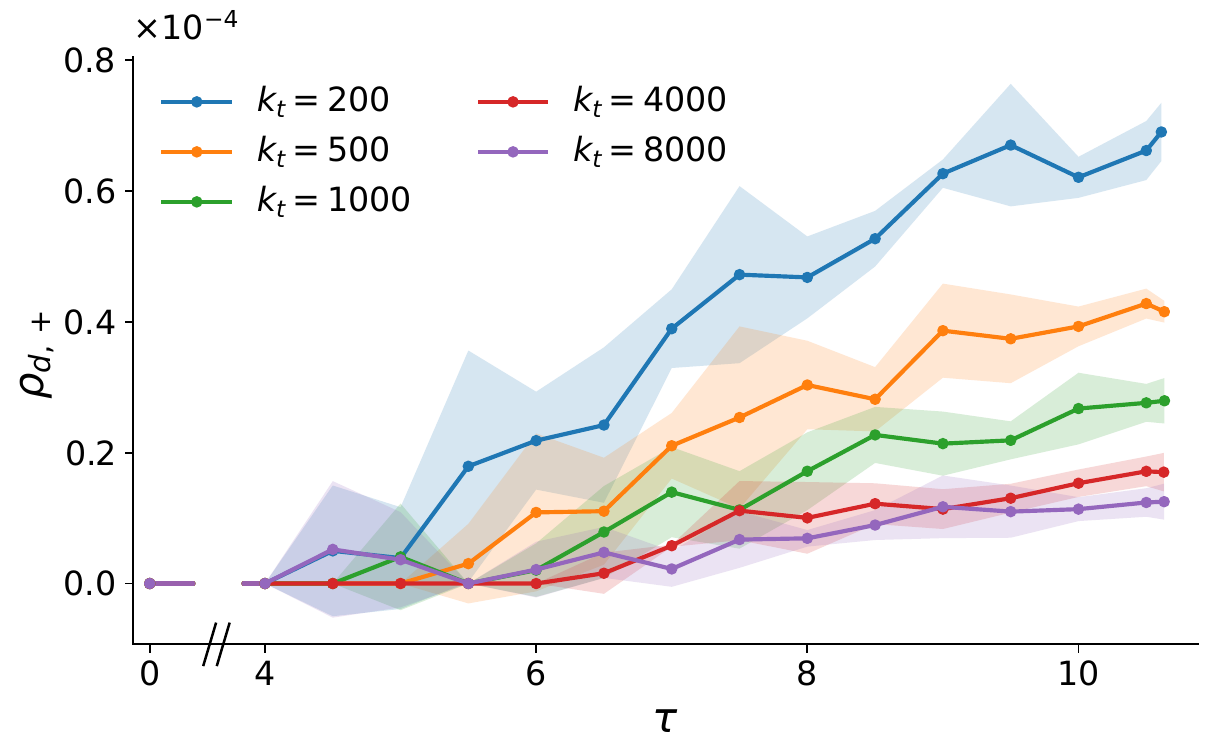
    }
\end{subfigure}

\vspace{0.6em}

\begin{subfigure}[t]{0.49\linewidth}
    \centering
    \phantomsubcaption
    \label{fig:negative_defects_density_vs_generation}

    \panelimage{C}{
      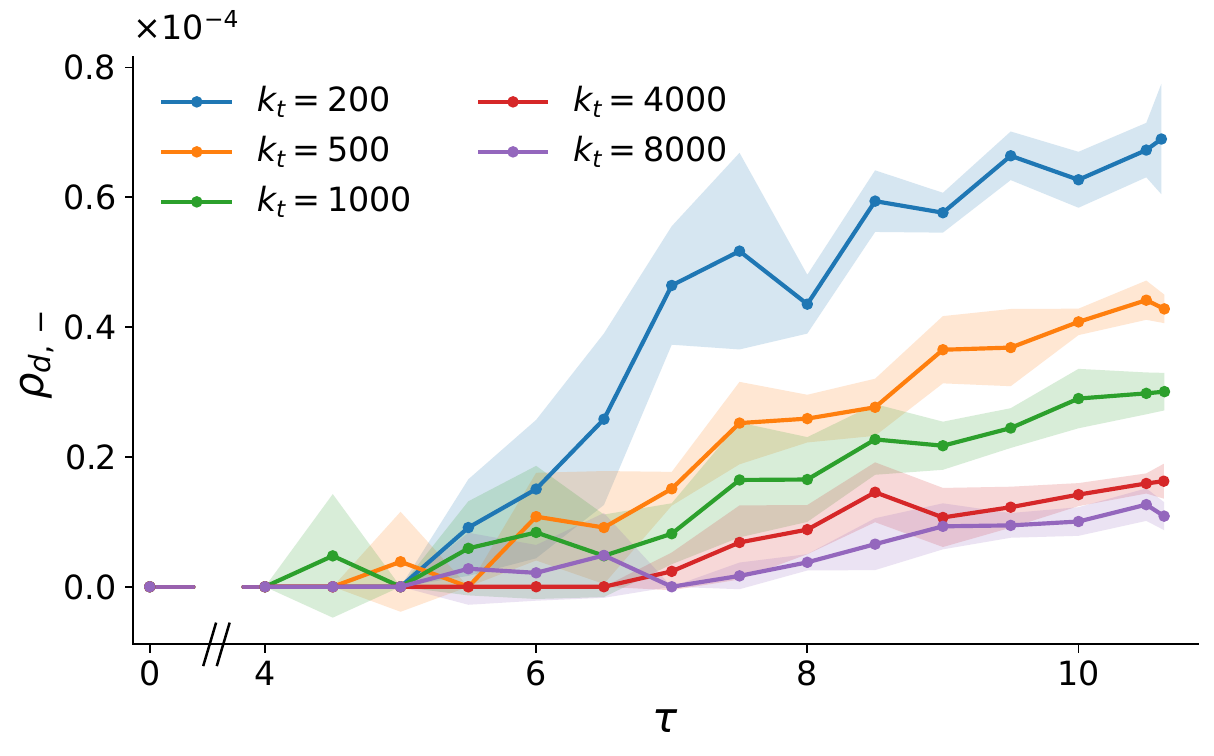
    }
\end{subfigure}
\hfill
\begin{subfigure}[t]{0.49\linewidth}
    \centering
    \phantomsubcaption
    \label{fig:final_density_powerlaw_fit}

    \panelimage{D}{
      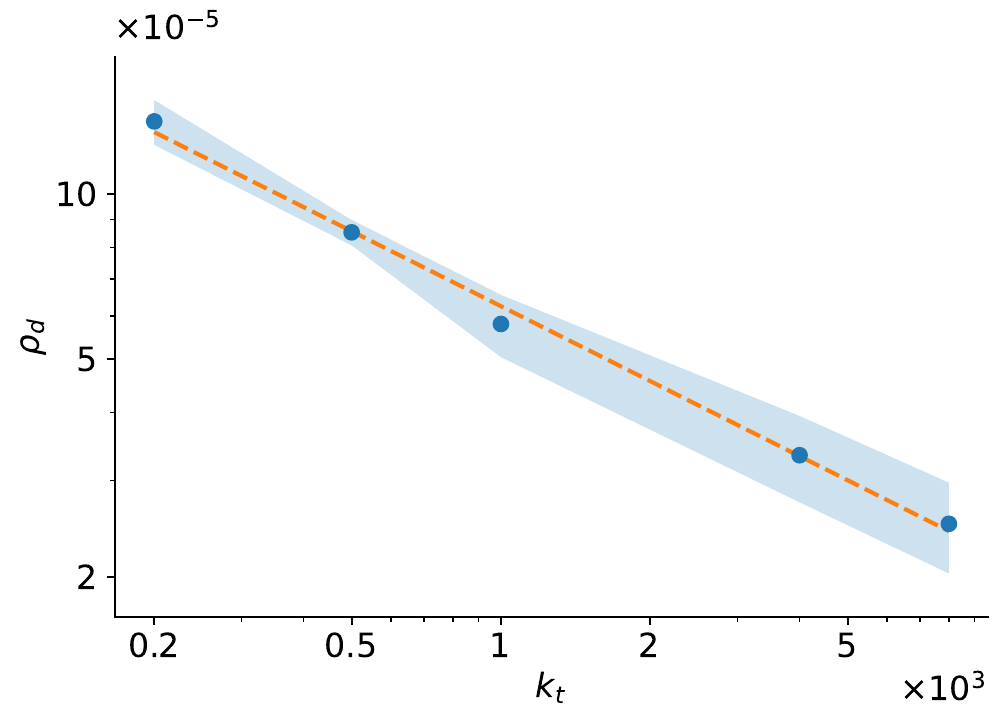
    }
\end{subfigure}

\caption{\textbf{Time evolution of the topological defect density with respect to topological charges as a function of cellular stiffness.}
(\textbf{A}) Defect density as a function of generation for different stiffness values $k_t$.
(\textbf{B}) Density of $+1/2$ defects as a function of generation for different stiffness values $k_t$.
(\textbf{C}) Density of $-1/2$ defects as a function of generation for different stiffness values $k_t$.
(\textbf{D}) Power-law fit of the defect density at the final state as a function of $k_t$. The power-law fit $y=ax^b$ is given by $\rho_d = 1.4 \times 10^{-3} k_t^{-0.45}$. For panels \textbf{A, B, C}, the horizontal axes represent time in units of the effective colony doubling time $\tau$, defined in Eq.~\eqref{eq:generation}.
}
\label{fig:defect_density_and_powerlaw}

\end{figure*}

As shown in Fig.~\ref{fig:defect_density_and_powerlaw}A, the defect density follows nearly the same trend as the total number of defects. Softer bacteria produce a higher density of defects, whereas stiffer bacteria produce a lower one. Therefore, the effect of stiffness is clearly seen not only in the total defect number but also in the defect density. In Fig.~\ref{fig:defect_density_and_powerlaw}D, we plot the final-state defect density against $k_t$ on a log-log scale. The data are well fitted by a power law, $\rho_{d} \sim k_t^{-0.455}$, which scales approximately as the inverse square root of bending stiffness, showing that the final defect density decreases in a systematic way as the bacteria become stiffer.

\subsection{Colony-scale topological field}

\begin{figure*}[!t]
\centering

\begin{subfigure}[t]{0.4\linewidth}
    \centering
    \phantomsubcaption
    \label{fig:heatmap_kt500}

    \panelimage{A}{
      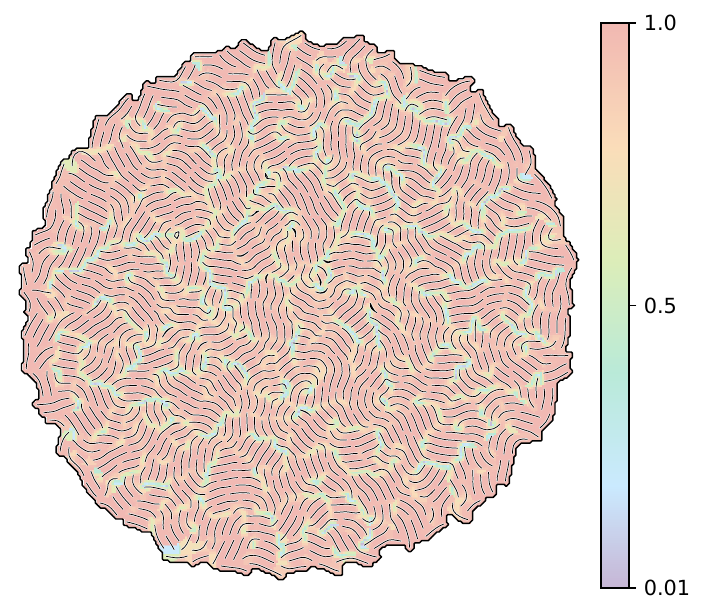
    }
\end{subfigure}
\hfill
\begin{subfigure}[t]{0.4\linewidth}
    \centering
    \phantomsubcaption
    \label{fig:heatmap_kt1000}

    \panelimage{B}{
      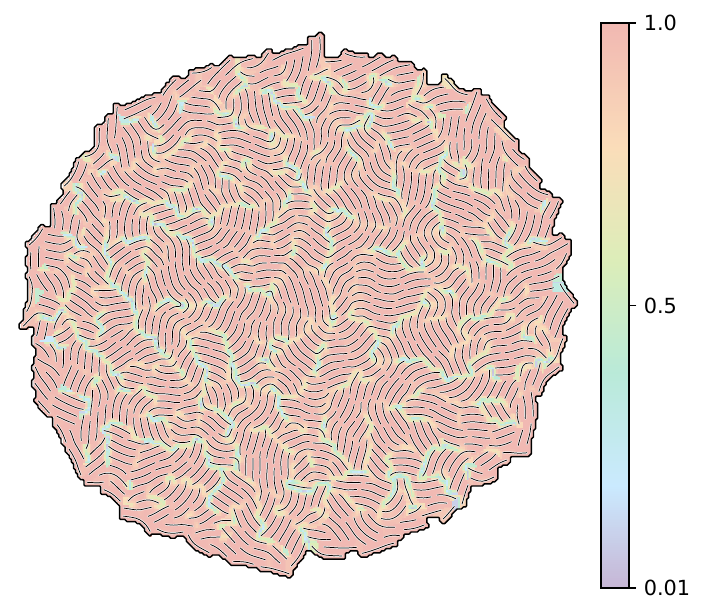
    }
\end{subfigure}

\vspace{0.5em}

\begin{subfigure}[t]{0.4\linewidth}
    \centering
    \phantomsubcaption
    \label{fig:heatmap_kt4000}

    \panelimage{C}{
      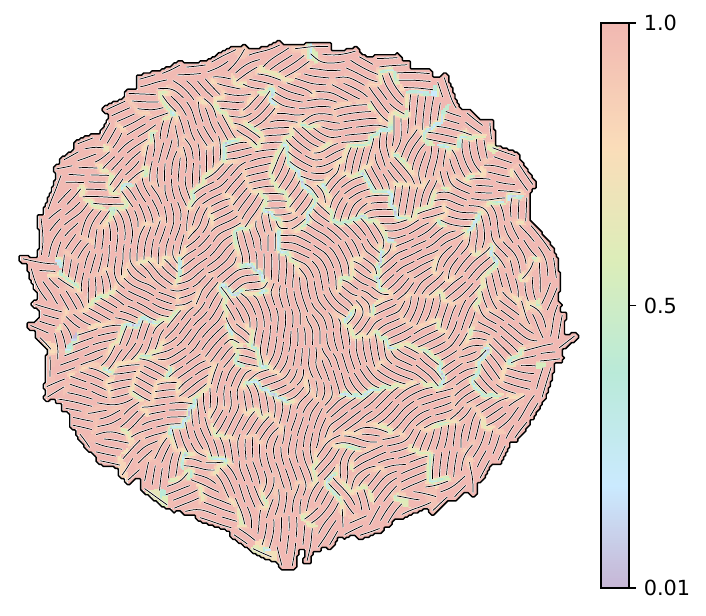
    }
\end{subfigure}
\hfill
\begin{subfigure}[t]{0.4\linewidth}
    \centering
    \phantomsubcaption
    \label{fig:heatmap_kt8000}

    \panelimage{D}{
      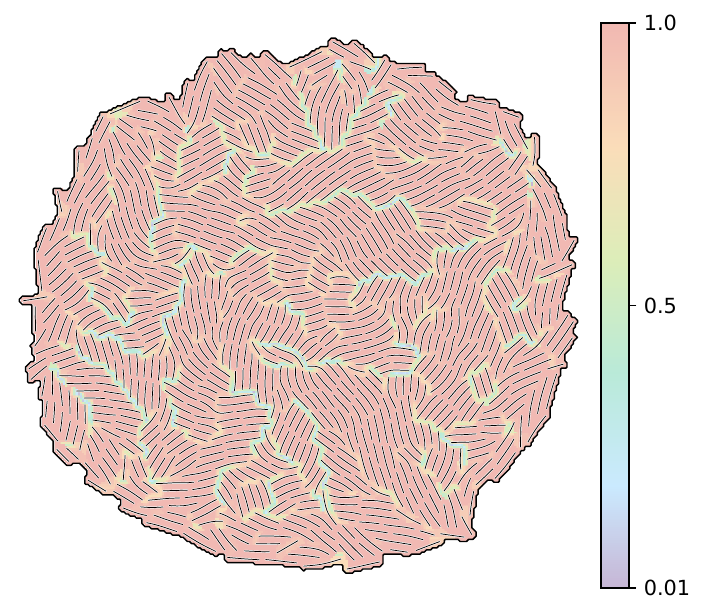
    }
\end{subfigure}

\caption{
\textbf{Topological maps of representative colonies with different bending stiffness,$k_t$.}
(\textbf{A}) $k_t=500$,
(\textbf{B}) $k_t=1000$,
(\textbf{C}) $k_t=4000$, and
(\textbf{D}) $k_t=8000$.
In each panel, the internal linear springs of the bacteria are shown in black, and the background color shows the coarse-grained orientational order field used in the defect analysis.
The same color scale is used in all panels. The color bars indicate the coarse-grained orientational order parameter $S_R$ defined in Eq.~\ref{eq:S_R}. All images correspond to the 10$^{th}$ generation in the timescale.
}
\label{fig:heatmaps_final_state}
\end{figure*}

To understand the spatiotemporal distribution of the defects, we visualize the topological field at the later stages of the colony expansion. Following the mapping approach used in Fig.~3(b) of \cite{rani2024growing}, we show here representative final colonies for several values of $k_t$, with the bacteria's internal linear springs shown in black and the coarse-grained orientational field ($S_R$) in the background. As shown in Fig.~\ref{fig:heatmaps_final_state}, regions of low orientational order appear only in certain localized regions of the colony, whereas most of the colony remains relatively ordered. The maps also suggest that, for the colonies made of soft bacterial cells, the low-order points were more abundant, whereas for stiffer bacteria, such regions were less abundant. This spatial trend is consistent with the decrease in the total number of defects, as well as the corresponding areal density of defects, with increasing $k_t$.

We further examine the spatial organization of the low-order regions in the colony, relative to their neighborhood. Highly ordered regions correspond to values close to $S_R\simeq 1$, whereas low-order regions appear as weaker-contrast structures in the heat maps. Additionally, these low-order regions are observed to be connected to each other, forming network-like features, which we next analyze. Recalling the scalar order parameter $S_R$ defined in Eq.~\eqref{eq:S_R}, we extract the low-order part of the colony by applying a threshold $S_{\mathrm{th}}$ to the scalar order field. For each value of $S_{\mathrm{th}}$, we keep the grid cells satisfying

\begin{equation}
S_R \leq S_{\mathrm{th}}.
\label{eq:low_order_threshold_betti}
\end{equation}

\begin{figure*}[!t]
\centering

\begin{subfigure}[t]{0.4\linewidth}
    \centering
    \phantomsubcaption
    \label{fig:low_order_map_kt500}

    \panelimage{A}{
      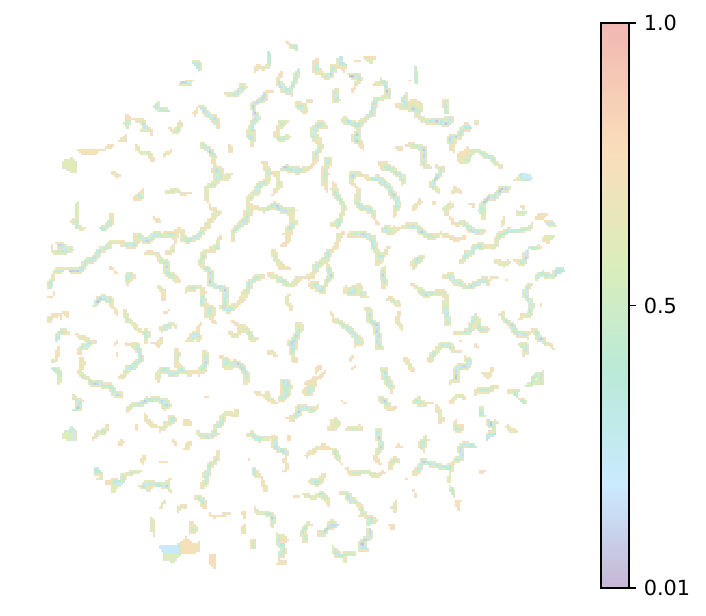
    }
\end{subfigure}
\hfill
\begin{subfigure}[t]{0.4\linewidth}
    \centering
    \phantomsubcaption
    \label{fig:low_order_map_kt1000}

    \panelimage{B}{
      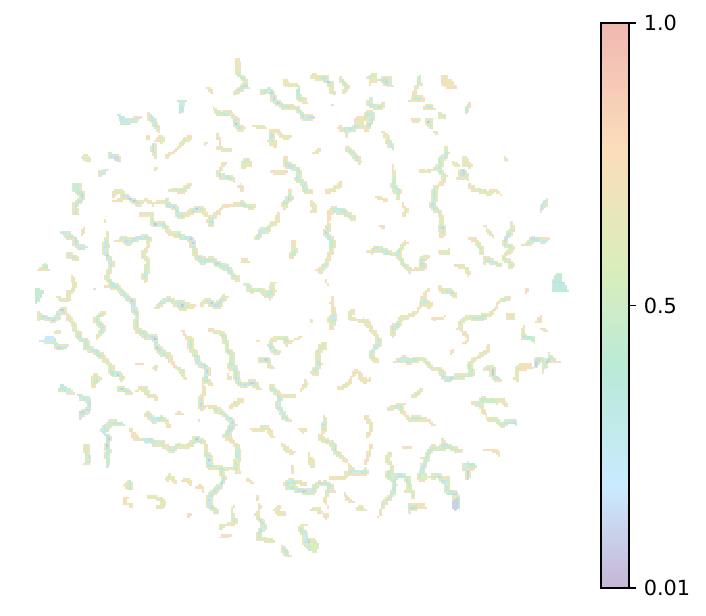
    }
\end{subfigure}


\begin{subfigure}[t]{0.4\linewidth}
    \centering
    \phantomsubcaption
    \label{fig:low_order_map_kt4000}

    \panelimage{C}{
      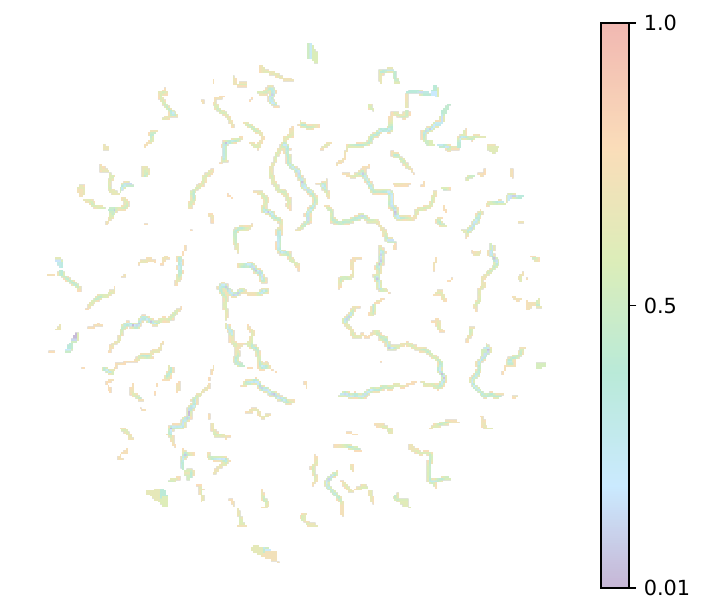
    }
\end{subfigure}
\hfill
\begin{subfigure}[t]{0.4\linewidth}
    \centering
    \phantomsubcaption
    \label{fig:low_order_map_kt8000}

    \panelimage{D}{
      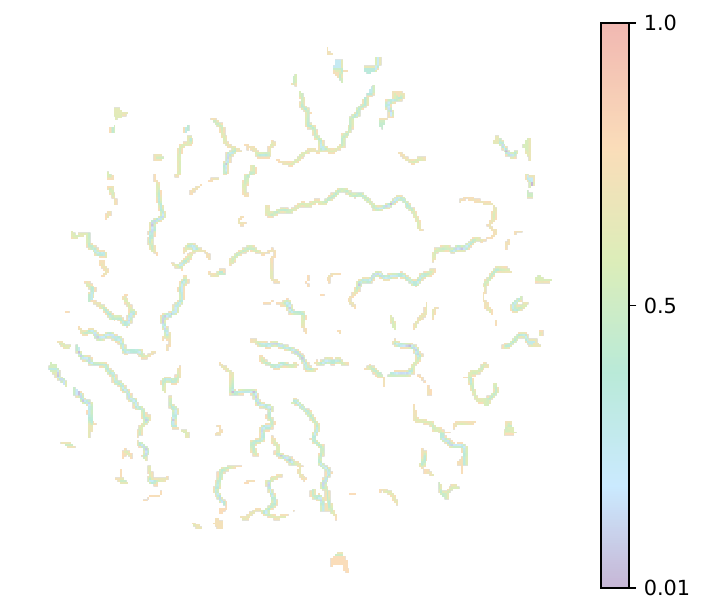
    }
\end{subfigure}

\caption{
\textbf{Low-order maps extracted from the full orientational-order maps shown in Fig.~\ref{fig:heatmaps_final_state}.}
For each panel, the high-order regions with $S_R>S_{\mathrm{th}}$ are removed, and only the low-order regions with $S_R\leq S_{\mathrm{th}}$ are retained, where $S_{th}=0.85$.
The extracted regions therefore depend on the chosen threshold $S_{\mathrm{th}}$.
The panels show representative final-state colonies with
(\textbf{A}) $k_t=500$, (\textbf{B}) $k_t=1000$, (\textbf{C}) $k_t=4000$, and (\textbf{D}) $k_t=8000$.
The color bars indicate the coarse-grained orientational order parameter $S_R$ defined in Eq.~\ref{eq:S_R}. }
\label{fig:low_order_maps_final_state}
\end{figure*}

These grid cells define the low-order regions we subsequently use for the network analysis. A smaller value of $S_{\mathrm{th}}$ selects only the most disordered regions, whereas a larger value of $S_{\mathrm{th}}$ includes a broader part of the colony in Fig.~\ref{fig:heatmaps_final_state}. By changing the stiffness $k_t$ and $S_{\mathrm{th}}$, we examine how the connectivity of the extracted low-order structure depends on the softness of bacteria as well as the threshold order parameter. We next construct a graph from the low-order region extracted from the heat map. For a given threshold, the higher order grid cells, with $S_R>S_{\mathrm{th}}$, are removed, and the remaining low-order regions with $S_R\leq S_{\mathrm{th}}$ are retained. Representative examples of the resulting maps are shown in Fig.~\ref{fig:low_order_maps_final_state}.

From the low-order regions remaining, we obtain a central line structure and represent it as a line network. This line network is then interpreted as a graph,

\begin{equation}
G_{S_{\mathrm{th}}}=(V_{S_{\mathrm{th}}},E_{S_{\mathrm{th}}}),
\label{eq:skeleton_graph_betti}
\end{equation}

where $V_{S_{\mathrm{th}}}$ is the set of vertices and $E_{S_{\mathrm{th}}}$ is the set of edges. In this graph representation, vertices correspond to endpoints and branching points of the line network, while edges correspond to the continuous segments connecting them. Thus, $G_{S_{\mathrm{th}}}$ describes how the low-order regions are connected, rather than the detailed width or shape of each region in the heat map.

\subsection{Betti number}

We characterize the topology of the extracted low-order network using the Betti numbers, which are used to quantify the connectivity and loop structure of a geometric object within the framework of topological data analysis \cite{porter2023topology, edelsbrunner2010computational}. More formally, for the graph $G_{S_{\mathrm{th}}}$, the $q$-th Betti number is defined from the $q$-th homology group as

\begin{equation}
\beta_q(G_{S_{\mathrm{th}}})=\dim H_q(G_{S_{\mathrm{th}}}).
\label{eq}
\end{equation}

In the present graph-based analysis, the two relevant quantities are $\beta_0$ and $\beta_1$, whereby the zeroth Betti number gives the number of connected components of the graph:

\begin{equation}
\beta_0(G_{S_{\mathrm{th}}})=N_{\mathrm{comp}}(G_{S_{\mathrm{th}}}).
\label{eq}
\end{equation}

Here, $N_{\mathrm{comp}}(G_{S_{\mathrm{th}}})$ denotes the number of connected components. Thus, $\beta_0$ measures how fragmented the low-order network is. A large value of $\beta_0$ indicates that the low-order regions are highly fragmented into many disconnected components. A small value of $\beta_0$ indicates that these regions are more connected. 

The quantity $\beta_1$ gives the number of independent cycles. Since $G_{S_{\mathrm{th}}}$ is a graph, it can be computed from the number of edges, vertices, and connected components:

\begin{equation}
\beta_1(G_{S_{\mathrm{th}}})=\lvert E_{S_{\mathrm{th}}}\rvert-\lvert V_{S_{\mathrm{th}}}\rvert+\beta_0(G_{S_{\mathrm{th}}}).
\label{eq}
\end{equation}

Here, $\lvert E_{S_{\mathrm{th}}}\rvert$ and $\lvert V_{S_{\mathrm{th}}}\rvert$ are the numbers of edges and vertices of the cleaned skeleton graph. Thus, $\beta_1$ quantifies independent loop-like structures in the low-order network. When $\beta_1$ is close to zero, the extracted structure is mainly tree-like or line-like. Larger values of $\beta_1$ indicate that the low-order network contains more closed paths.

We apply this procedure to the final-state colonies for each stiffness value $k_t$. For each $k_t$, the analysis is repeated over five independent simulation loops, and the mean and standard deviation of the Betti numbers are computed as functions of the threshold $S_{\mathrm{th}}$. The resulting curves $\beta_0(S_{\mathrm{th}})$ and $\beta_1(S_{\mathrm{th}})$ quantify how the fragmentation and loop structure of the low-order network depend on both the threshold and the bacterial stiffness.

\begin{figure*}[!t]
\centering
\begin{subfigure}[t]{0.4\linewidth}
\centering
\phantomsubcaption
\label{betti_beta0_threshold}

\panelimage{A}{
  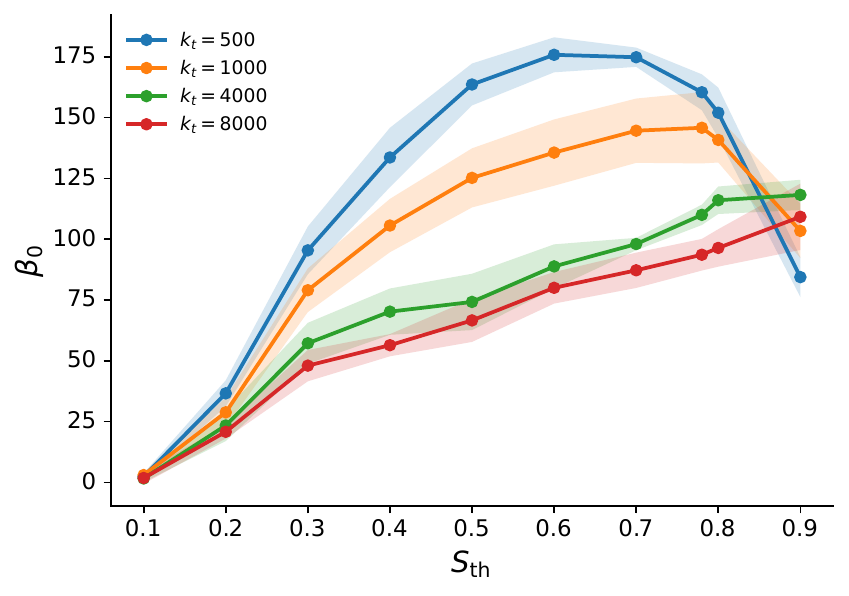
}
\end{subfigure}
\hfill
\begin{subfigure}[t]{0.4\linewidth}
\centering
\phantomsubcaption
\label{betti_beta1_threshold}

\panelimage{B}{
  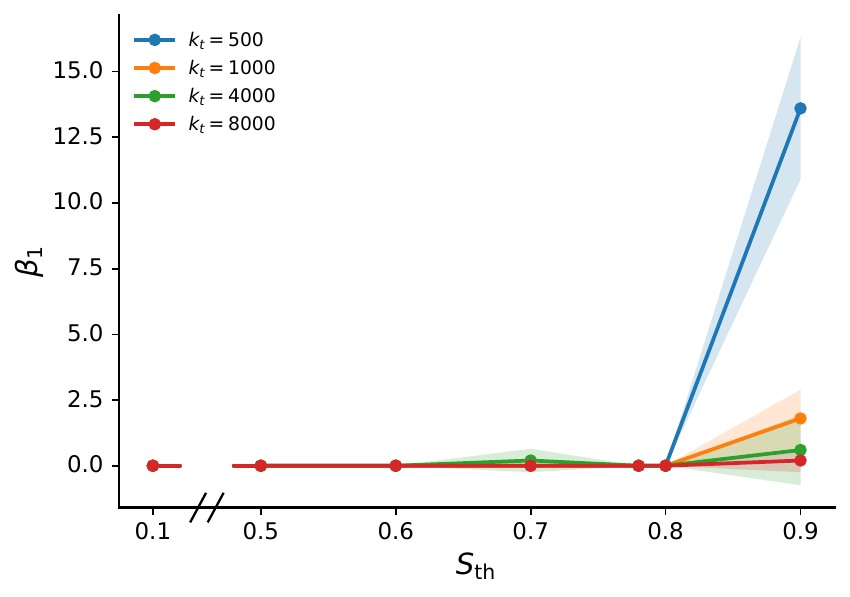
}
\end{subfigure}

\caption{\textbf{
Threshold dependence of Betti numbers obtained from the extracted low-order networks using topological data analysis.}
The x-axis represents the threshold $S_{\mathrm{th}}$ applied to the scalar order field $S_R$.
The y-axis represents (\textbf{A}) the zeroth Betti number $\beta_0$, which counts the number of connected components, and (\textbf{B}) the first Betti number $\beta_1$, which counts the number of independent cycles.
Each curve corresponds to a different stiffness value $k_t$.
Curves and shaded regions represent the mean and standard deviation over five independent simulation loops. 
}
\label{betti_threshold_dependence}
\end{figure*}

As shown in Fig.~\ref{betti_threshold_dependence}, the x-axis represents the threshold $S_{\mathrm{th}}$ applied to the scalar order field $S_R$, and the y-axis represents the Betti number. Panel (\textbf{A}) shows the $\beta_0$, and panel (\textbf{B}) shows the $\beta_1$. Each colored curve corresponds to a different stiffness value $k_t$, and the shaded regions represent the standard deviation over five independent simulation loops. We observe that the $\beta_0$ tends to be larger for smaller values of $k_t$, i.e., for colonies comprising softer bacteria, the extracted low-order regions are more fragmented. For larger $k_t$, i.e., corresponding to stiffer bacteria, $\beta_0$ stays low over most of the threshold range, suggesting that the low-order regions are less fragmented when the bacteria maintain a straighter rod-like shape. At the largest threshold value, $S_{\mathrm{th}}=0.9$, the tendency changes slightly, especially for $k_t=500$. With such a high threshold, only the regions with very large $S_R$ are removed, and the remaining region becomes much wider than at lower thresholds. In this case, regions which were separated at lower thresholds become connected in the extracted structure. This also explains the increase of $\beta_1$ for the softest case, where loop-like paths appear in the network. Thus, at high threshold values, the network structure is not only fragmented, but also contains more connected paths and some closed loops.

\section{Discussion}

In this work, we have investigated how the mechanical deformability of individual bacterial cells influences the emergence and spatial organization of topological defects in expanding bacterial colonies. By introducing cell bending stiffness as a tunable mechanical parameter in an agent-based biomechanical model, we demonstrate that single-cell mechanical properties can impact collective nematic organization, defect proliferation, and the colony-scale topological connectivity. Our results establish cellular compliance as a key control parameter, that governs self-organization in growing bacterial colonies, extending conventional descriptions of bacterial colonies based on rigid-particle models. An important feature of our approach is that bacterial deformability emerges dynamically from mechanical interactions during colony growth, rather than being prescribed through a fixed cell curvature or an imposed external constraints. In contrast to previous studies, our model allows individual cells to bend and deform in response to the evolving mechanical environment generated by growth, division, and cell-cell interactions. By excluding self-propulsion, we isolate the contribution of bending mechanics to growth-induced collective organization, providing a framework to investigate how cellular compliance alone modifies the emergent behavior of expanding colonies. Although the underlying mechanical model shares similarities with previous agent-based descriptions of growing bacterial populations, the quantitative relationships between bending stiffness, defect statistics, nematic domain morphology, and the topological data analyses presented here, advances our understanding of bacterial colony expansion. 

Our results reveal a systematic dependence of topological defect organization on cellular bending stiffness. In particular, the defect density decreases approximately as a power law with increasing bending stiffness, \(\rho_{\mathrm{d}} \sim k_t^{-0.455}\), indicating that softer cells promote a greater abundance of both positive and negative topological defects. This behavior suggests that enhanced cellular deformability introduces additional conformational degrees of freedom which contribute to local orientational heterogeneity and the formation of disordered nematic regions during colony expansion. Complementing this observation, the characteristic nematic micro-domain area increases approximately as a power law with bending stiffness, demonstrating that stiffer and straighter cells sustain larger regions of coherent orientational order. The approximately exponential distribution of micro-domain areas further indicates that bending stiffness regulates the characteristic spatial scale of nematic organization while retaining a similar statistical form of the domain-area distribution. 

In previous work \cite{you2018geometry}, the characteristic length scale of nematic micro-domains was related to the ratio of orientational elasticity $K_F$ to growth-induced active stress $\alpha$, giving $\ell_a^2 \sim K_F/|\alpha|$ \cite{you2018geometry}. Interestingly, the final-state mean micro-domain area shown in Fig.~\ref{fig:domain_size_scaling}(C) also follows an approximate power-law dependence on bacterial bending stiffness. A log-log fit gives $\langle A\rangle \sim k_t^{0.227}$, which is close to a quarter-power scaling, $\langle A\rangle \sim k_t^{1/4}$. Assuming that the scaling relation from the previous work also applies to deformable bacteria, this suggests $\ell_a^2 \sim K_F^{\mathrm{eff}}(k_t)/|\alpha^{\mathrm{eff}}(k_t)| \sim k_t^{1/4}$ within the investigated stiffness range. This suggests that the characteristic length scale depends on the bending stiffness of individual bacterial cells, which in experimental settings, could reveal a space-dependent active length-scale due to spatial variations in the local packing fraction \cite{wittmann2023collective} as well as the cell-surface adhesive interactions \cite{riedel2025bacterial}. Furthermore, in the limit $k_t \to \infty$, bacteria become effectively rigid rods, and the characteristic length scale is expected to approach a rigid-rod limit analogous to that considered in the previous work. A detailed investigation of how cell deformability affects the characteristic length scale and its possible spatial variation is future work. 

Finally, the Betti-number analysis reveals that bending stiffness influences the topology of low-nematic-order regions. Softer colonies exhibit more numerous and fragmented disordered regions, whereas stiffer cells maintain more spatially connected topological structures. The resulting topological network representation provides an additional perspective on the collective structure of bacterial colonies, capturing spatial relationships and connectivity patterns which cannot be fully characterized through defect densities or domain-area distributions alone. Importantly, the evolution of defect statistics and nematic micro-domain organization over time demonstrates that these mechanical effects are dynamically established as the colony expands, rather than being restricted to the end-point configurations \cite{janulevicius2010cell, janulevicius2015short, joshi2018interplay}.

In conclusion, our findings establish a connection between cell-scale mechanical compliance and colony-scale topological organization through a hierarchy of coupled processes involving cell deformation, orientational heterogeneity, defect proliferation, and nematic domain formation. This advances our understanding based on conventional rigid-rod models, and highlights the how cellular compliance adds degrees of freedom into the descriptions of microbial active matter. The topological network maps introduced in this work open interesting directions for future investigation, including a more detailed characterization of the network connectivity, fragmentation, and spatial correlations, which could reveal how collective topological structures emerge, reorganize, and evolve during colony expansion. Extending this analysis through persistent homology and other tools from computational topology may help distinguish topological features from transient structures and identify characteristic length scales associated with defect networks. Furthermore, incorporating additional biological and mechanical factors, including cell-cell adhesion, heterogeneous growth rates, cell-wall mechanics, and active self-propulsion, would allow the interplay between cellular biomechanics and collective activity to be explored in a more realistic manner. Ultimately, connecting these theoretical predictions with experimental measurements of bacterial cell deformation and nematic defect dynamics could provide new insights into how microscopic cellular mechanics regulate the collective organization and topology of growing microbial populations.



\section*{Funding \& Acknowledgements}  
H.H. acknowledges the support of the Agence Nationale de la Recherche through the MilaDy project, Grant No. ANR-25-CE51-0077-02. The authors acknowledge financial support from the Institute for Advanced Studies, University of Luxembourg (AUDACITY Grant IAS-21/CAMEOS to A.S.) and the Luxembourg National Research Fund (FNR) through ATTRACT Investigator Grant (A17/MS/ 11572821/MBRACE) and a CORE Grant (C19/MS/13719464/TOPOFLUME/Sengupta) to A.S. This project is supported by the European Research Council's ERC Consolidator Grant, MicroPAS (to A.S.), under the European Union’s Horizon Europe research and innovation programme (grant agreement No. 101231075). H.H. acknowledges S. Hecht and D. Peurichard for their contributions and discussions during the development of the spring-based mechanical model of deformable cells in an earlier research project. A.S. thanks M.G. Mazza, T. Banerjee, and H. L\"{o}wen for insightful discussions during the course of this work. 

\section*{Author Contributions}  A.S. conceptualized, planned, and supervised the project. H.H. carried out the simulations, analyzed the data, and prepared the figures with input from A.S. Both authors co-developed the methodology and statistical tools for this study, and wrote the manuscript. 

\section*{AI Usage Disclosure} OpenAI ChatGPT (GPT-6.2 Sol) was occasionally used only for the purpose of language editing. All AI-assisted content was critically reviewed, verified, and revised by the authors. The Authors take full responsibility for the content of the manuscript. Generative AI was not used for data analysis or figure generation.

\section*{Data Availability Statement}  
All relevant data supporting the findings are included in the manuscript.  The data supporting the findings of this study are available from the authors upon reasonable request.  

\section*{Conflict of Interest Statement}  The authors declare no competing interests.   %

\clearpage

\setcounter{figure}{0}
\renewcommand{\thefigure}{S\arabic{figure}}

\renewcommand{\thetable}{S\arabic{table}}
\setcounter{table}{0}

\onecolumngrid

\section*{Supplementary Information}

\section*{Glossary of Symbols and Simulation Parameters}

\begingroup
\footnotesize
\renewcommand{\arraystretch}{1.10}
\setlength{\tabcolsep}{3pt}

\refstepcounter{table}
\label{tab:glossary}
\noindent\textbf{Table \thetable.
Glossary of symbols and simulation
parameters used in this study.}
\par\medskip

\tablehead{%
\toprule
\textbf{Symbol} &
\textbf{Definition} &
\textbf{Simulation value} \\
\midrule
}

\tabletail{\bottomrule}

\begin{supertabular}{
@{}p{0.13\linewidth}
p{0.54\linewidth}
p{0.24\linewidth}@{}
}

\multicolumn{3}{l}{\textit{Mechanical and growth parameters}} \\[0.15em]

$R$
&
Radius of each disk representing a bacterium
&
$11$
\\

$l$
&
Rest length of the linear spring connecting adjacent disks
&
$11$
\\

$k_s$
&
Linear spring stiffness controlling axial deformation of a bacterium
&
$1000$
\\

$k_t$
&
Torsional spring constant controlling bacterial bending stiffness
&
$200,\,500,\,1000,\,4000,\,8000$
\\

$k_c$
&
Strength of the steric repulsive interaction between bacteria
&
$2000$
\\

$\theta_0$
&
Rest angle of the torsional spring
&
$\pi$
\\

$\mu$
&
Friction coefficient in the overdamped equation of motion
&
$1$
\\

$g$
&
Growth rate of an individual bacterium
&
$0.029$
\\

$L_d$
&
Bacterial division-length threshold
&
$121.4$
\\

$L_{\mathrm{th}}$
&
Theoretical bacterial length used to prescribe exponential growth
&
--
\\

$N_k(t)$
&
Number of disks composing bacterium $k$ at time $t$
&
--
\\

$M(t)$
&
Number of bacteria in the colony at time $t$
&
--
\\

\midrule

\multicolumn{3}{l}{\textit{Colony growth and generation}} \\[0.15em]

$\ell_k(t)$
&
Length of bacterium $k$ at time $t$
&
--
\\

$L_{\mathrm{tot}}(t)$
&
Total bacterial length in the colony
&
--
\\

$g_{\mathrm{eff}}$
&
Effective colony growth rate obtained from $L_{\mathrm{tot}}(t)$
&
--
\\

$\tau$
&
Effective colony doubling time,
$\tau=\log 2/g_{\mathrm{eff}}$
&
--
\\

$G(t)$
&
Colony generation defined from the increase in total colony length
&
--
\\

\midrule

\multicolumn{3}{l}{\textit{Orientational and microdomain analysis}} \\[0.15em]

$\theta$
&
Bacterial orientation angle used in the colony snapshots
&
--
\\

$\phi$
&
Local segment orientation used to construct the nematic field
&
--
\\

$\Phi$
&
Local nematic director angle
&
--
\\

$S_R$
&
Local orientational-order parameter
&
--
\\

$A$
&
Microdomain area
&
--
\\

$\langle A\rangle$
&
Mean microdomain area
&
--
\\

$P(A)$
&
Probability density of microdomain area $A$
&
--
\\

$A^*$
&
Characteristic domain area obtained from
$P(A)\sim\exp(-A/A^*)$
&
--
\\

\midrule

\multicolumn{3}{l}{\textit{Topological-defect analysis}} \\[0.15em]

$N_d$
&
Total number of topological defects
&
--
\\

$N_{d,+}$
&
Number of $+1/2$ topological defects
&
--
\\

$N_{d,-}$
&
Number of $-1/2$ topological defects
&
--
\\

$\rho_d$
&
Topological defect density
&
--
\\

$\rho_{d,+}$
&
Density of $+1/2$ topological defects
&
--
\\

$\rho_{d,-}$
&
Density of $-1/2$ topological defects
&
--
\\

\midrule

\multicolumn{3}{l}{\textit{Low-order network and topological analysis}} \\[0.15em]

$S_{\mathrm{th}}$
&
Threshold applied to $S_R$ to extract low-orientational-order regions
&
--
\\

$G_{S_{\mathrm{th}}}$
&
Graph representing the extracted low-order network at threshold
$S_{\mathrm{th}}$
&
--
\\

$V_{S_{\mathrm{th}}}$
&
Set of vertices of the low-order network
&
--
\\

$E_{S_{\mathrm{th}}}$
&
Set of edges of the low-order network
&
--
\\

$\beta_0$
&
Zeroth Betti number; number of connected components
&
--
\\

$\beta_1$
&
First Betti number; number of independent cycles
&
--
\\

\bottomrule
\end{supertabular}

\endgroup


\section*{Supplementary Figures}

\addcontentsline{toc}{section}{Supplementary Figures}

\begin{figure*}[!t]
\centering

\subcaptionbox{}{\includegraphics[width=0.31\linewidth]{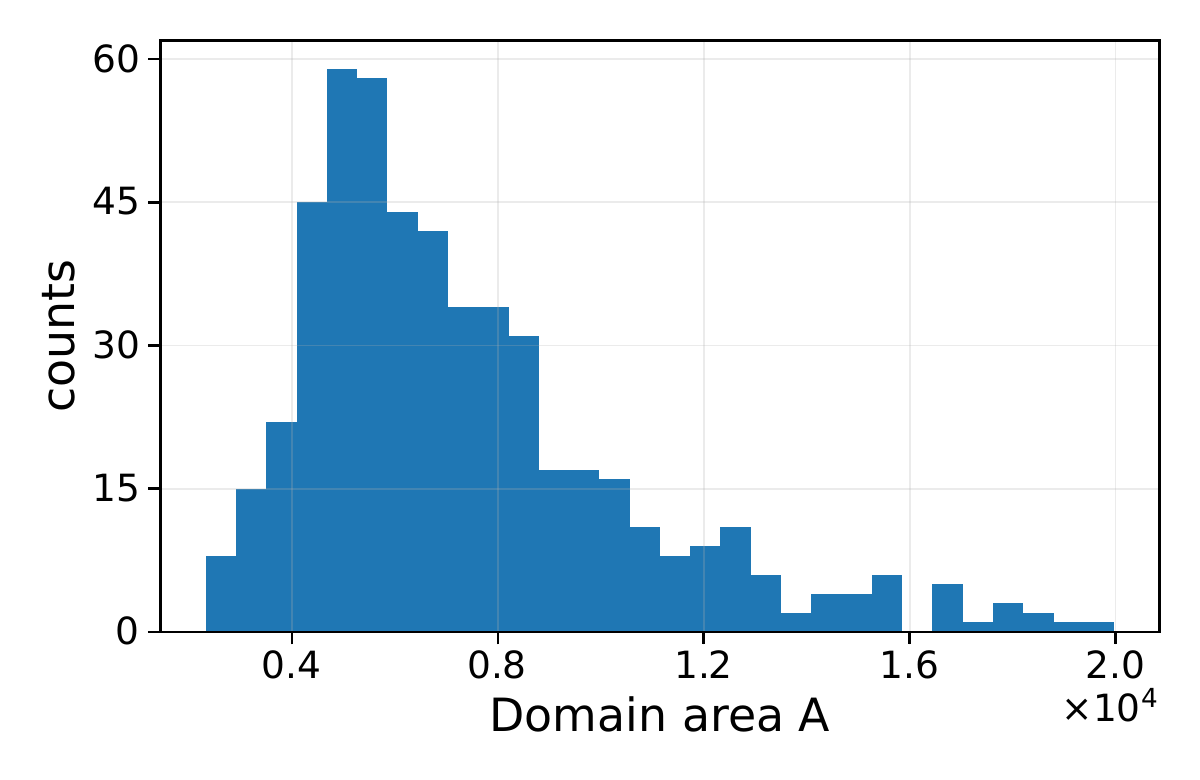}\label{fig:Ahist_kt200}}
\hfill
\subcaptionbox{}{\includegraphics[width=0.31\linewidth]{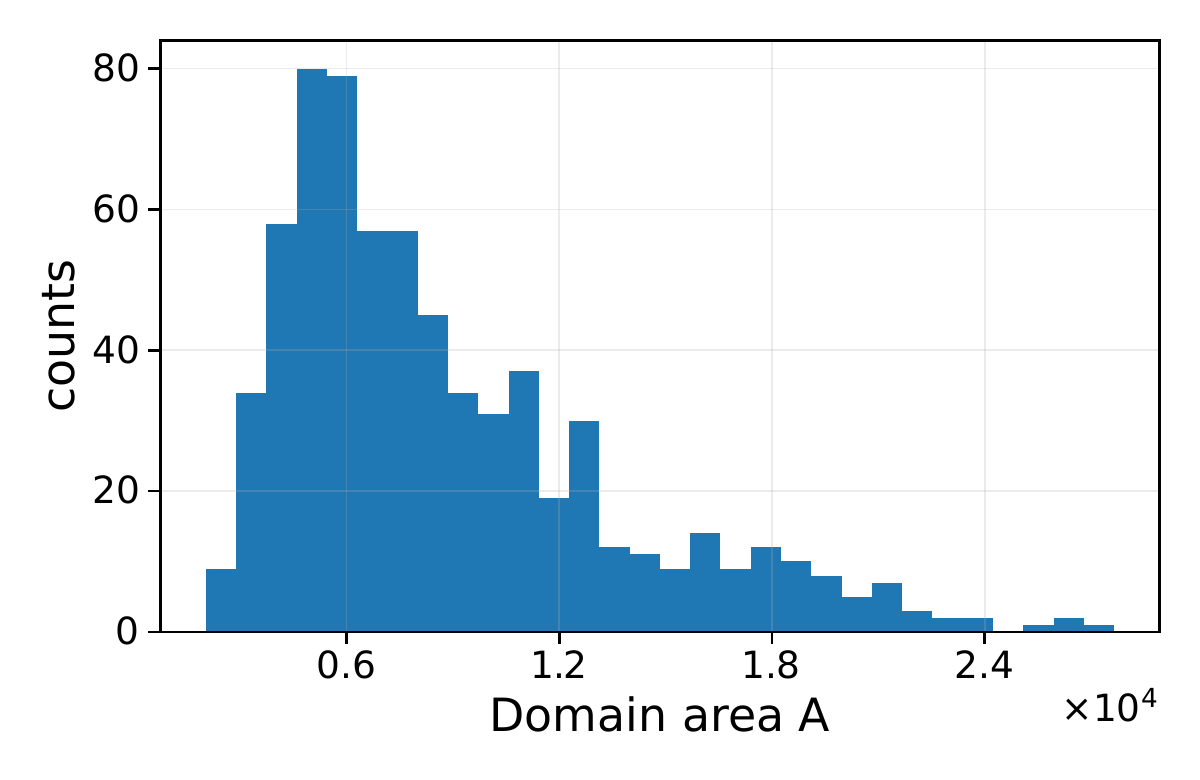}\label{fig:Ahist_kt500}}
\hfill
\subcaptionbox{}{\includegraphics[width=0.31\linewidth]{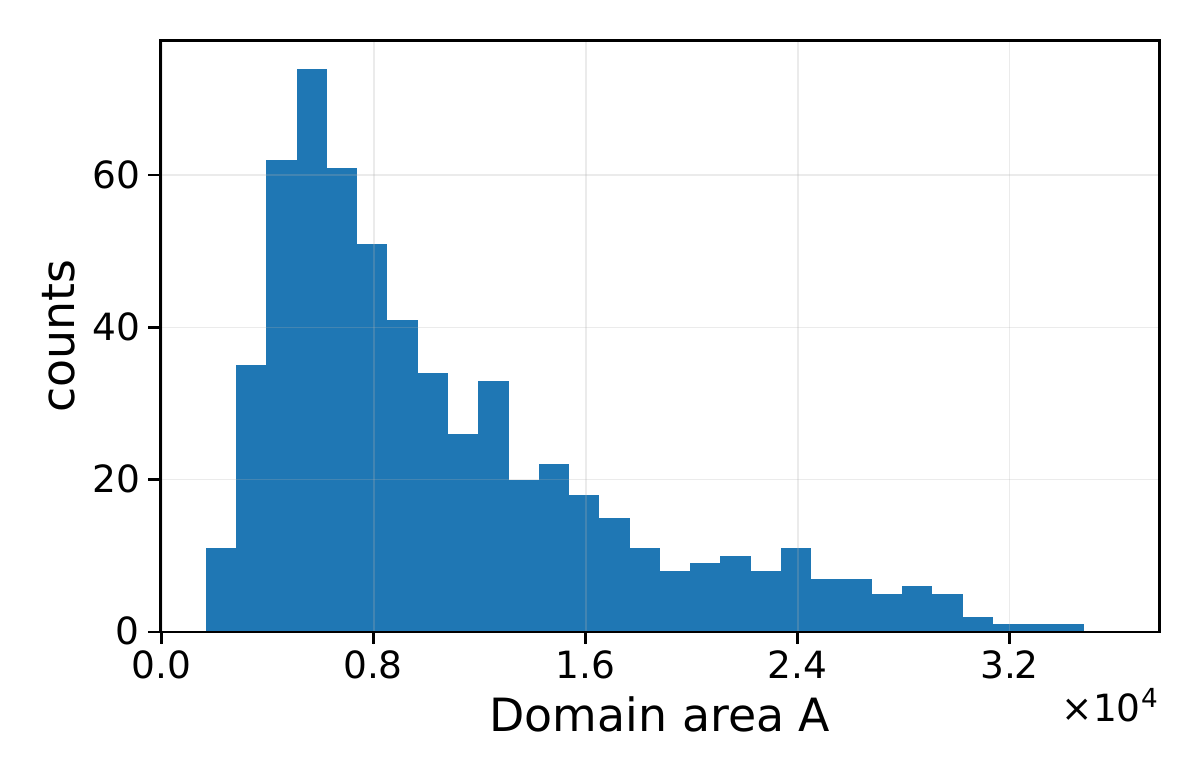}\label{fig:Ahist_kt1000}}
\makebox[\linewidth][c]{%
\subcaptionbox{}{\includegraphics[width=0.38\linewidth]{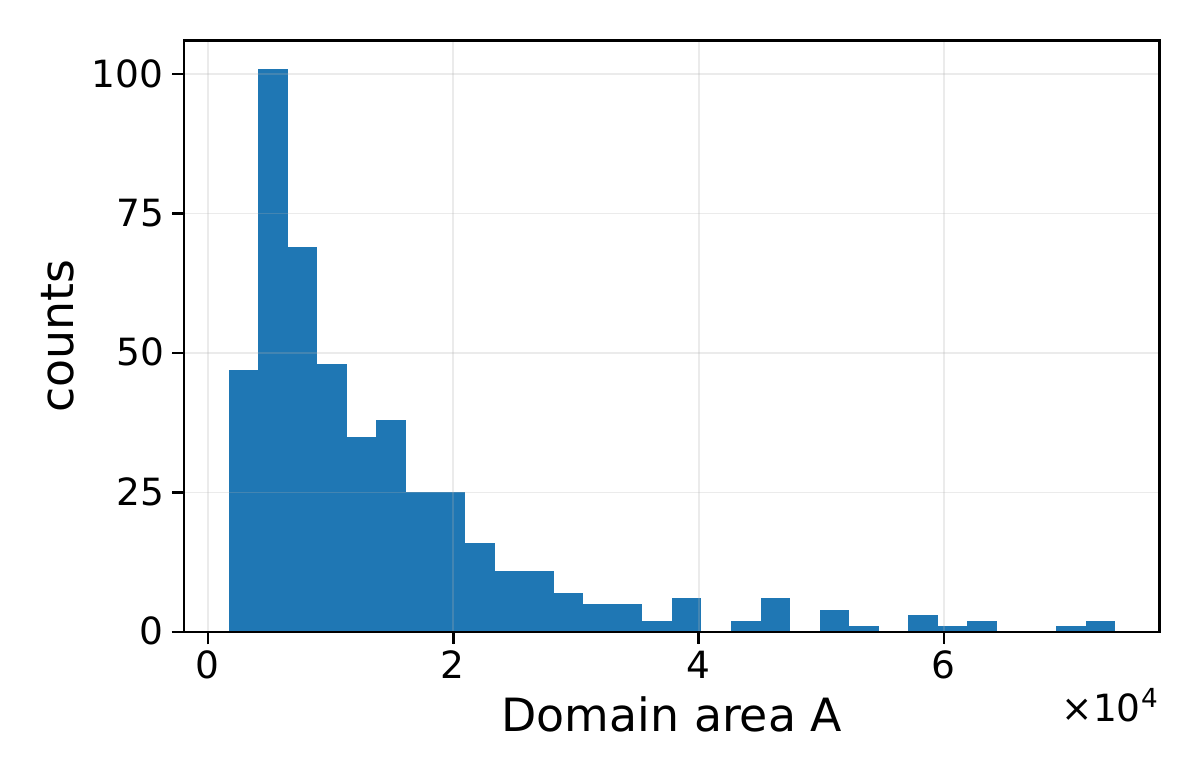}\label{fig:Ahist_kt4000}}
\hspace{0.04\linewidth}
\subcaptionbox{}{\includegraphics[width=0.38\linewidth]{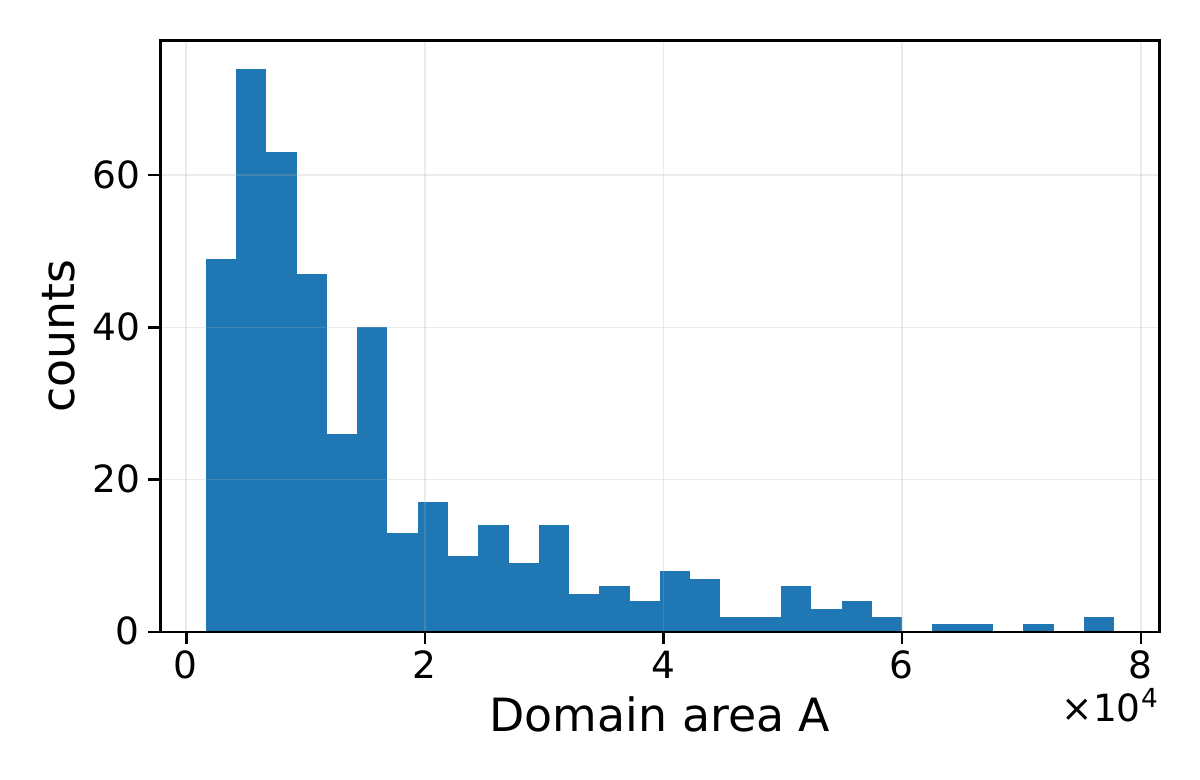}\label{fig:Ahist_kt8000}}
}

\caption{
Histograms of the final-state domain area counts for different stiffness values:
(a) $k_t=200$,
(b) $k_t=500$,
(c) $k_t=1000$,
(d) $k_t=4000$, and
(e) $k_t=8000$.
These panels show the raw counts of domain areas before normalization.
}
\label{fig:supp_Ahist_all}
\end{figure*}

\begin{figure*}[!t]
\centering

\subcaptionbox{}{%
    \includegraphics[width=0.31\linewidth]{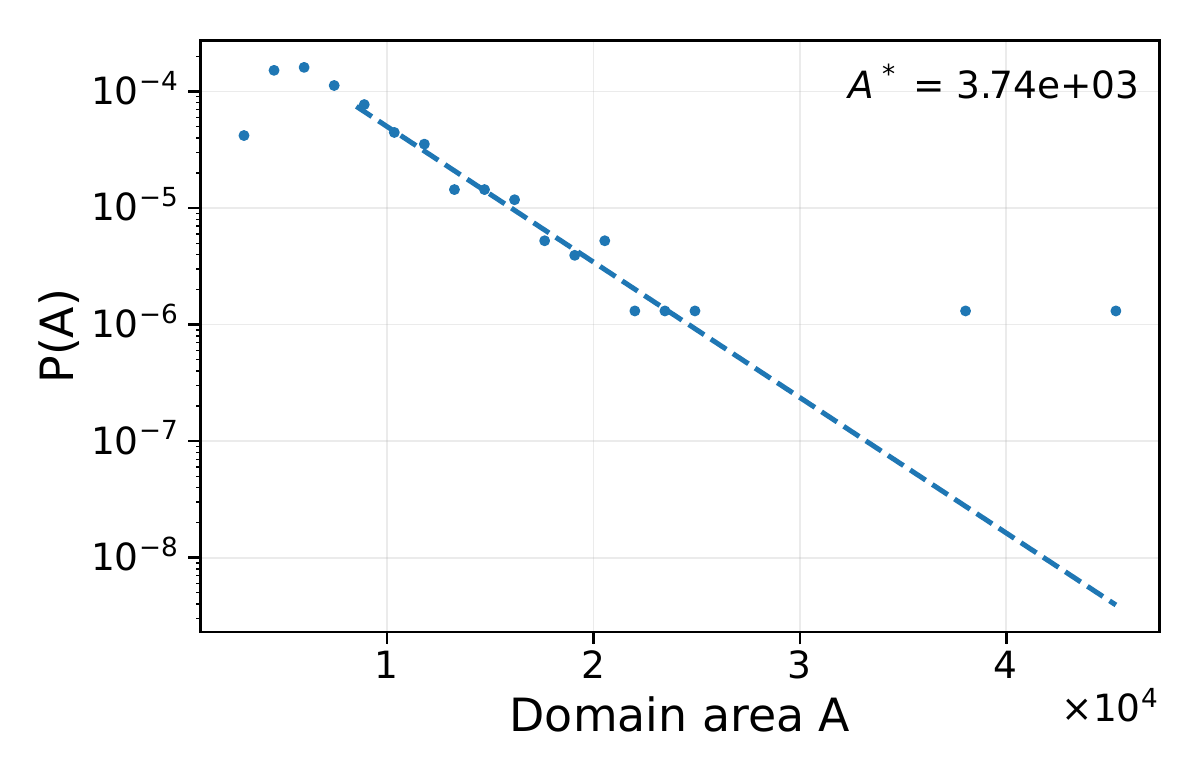}
    \label{fig:PA_tail_kt200}
}
\hfill
\subcaptionbox{}{%
    \includegraphics[width=0.31\linewidth]{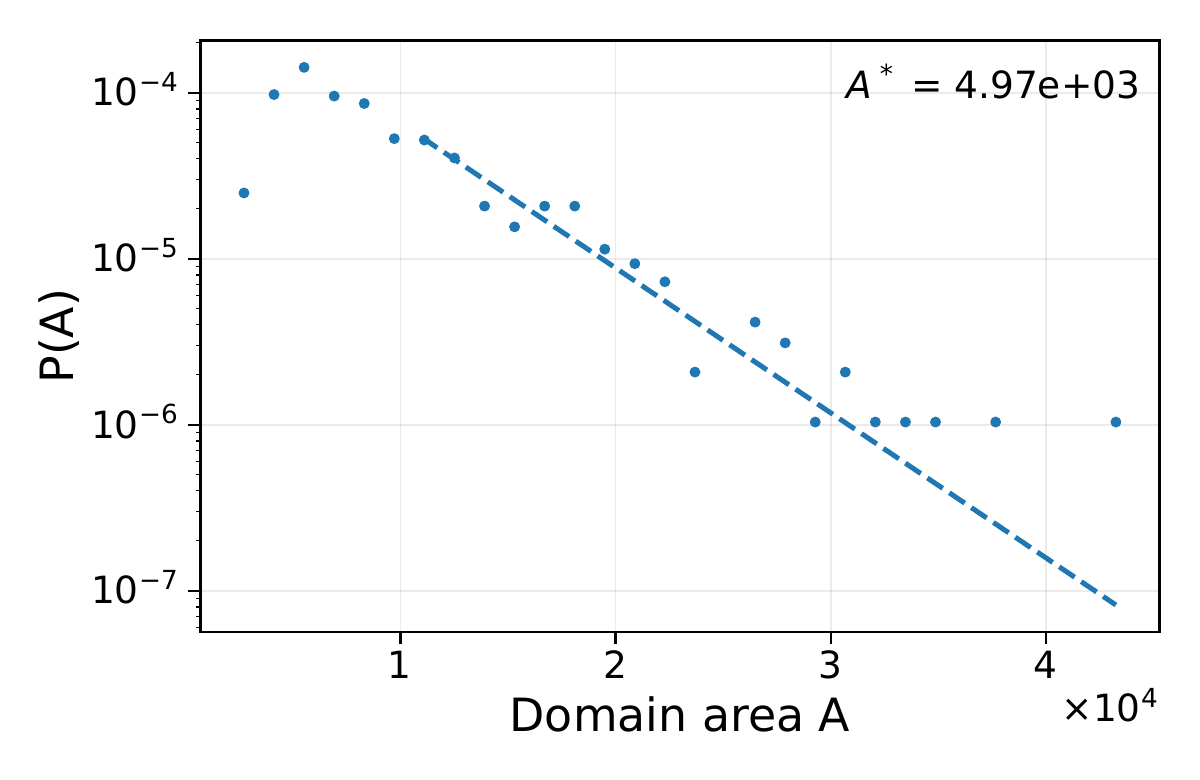}
    \label{fig:PA_tail_kt500}
}
\hfill
\subcaptionbox{}{%
    \includegraphics[width=0.31\linewidth]{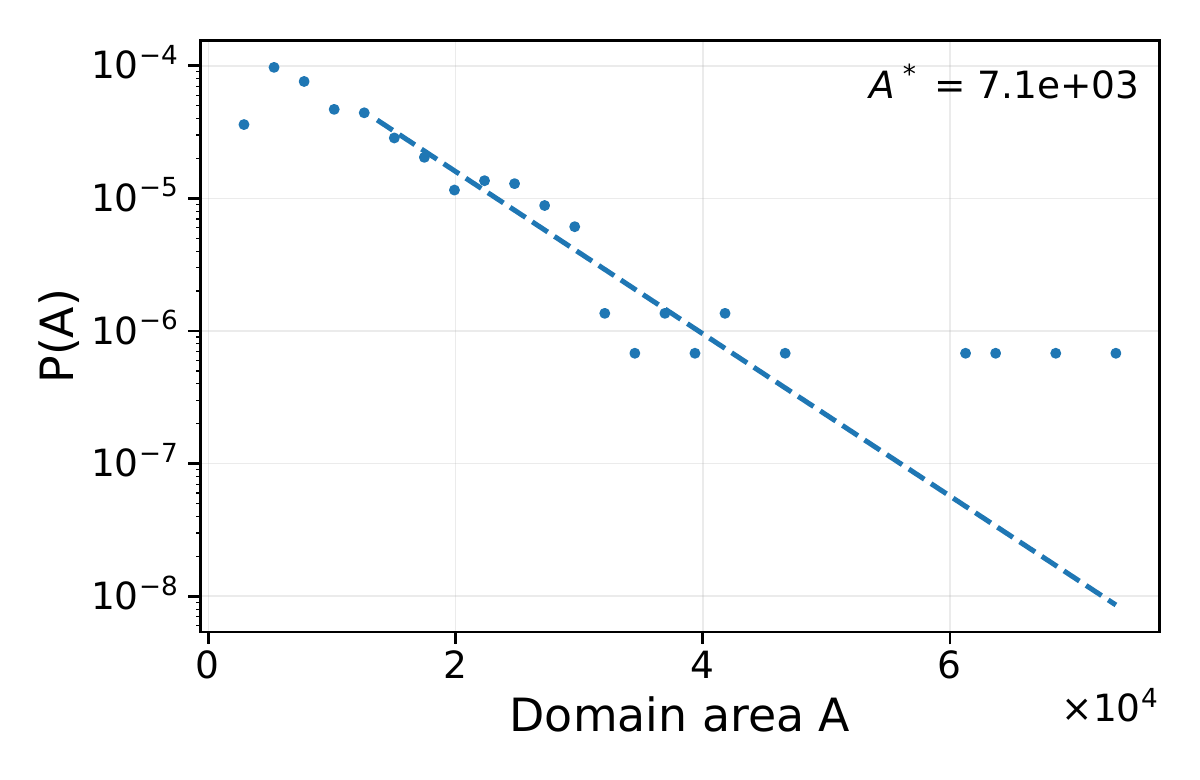}
    \label{fig:PA_tail_kt1000}
}

\makebox[\linewidth][c]{%
\subcaptionbox{}{%
    \includegraphics[width=0.38\linewidth]{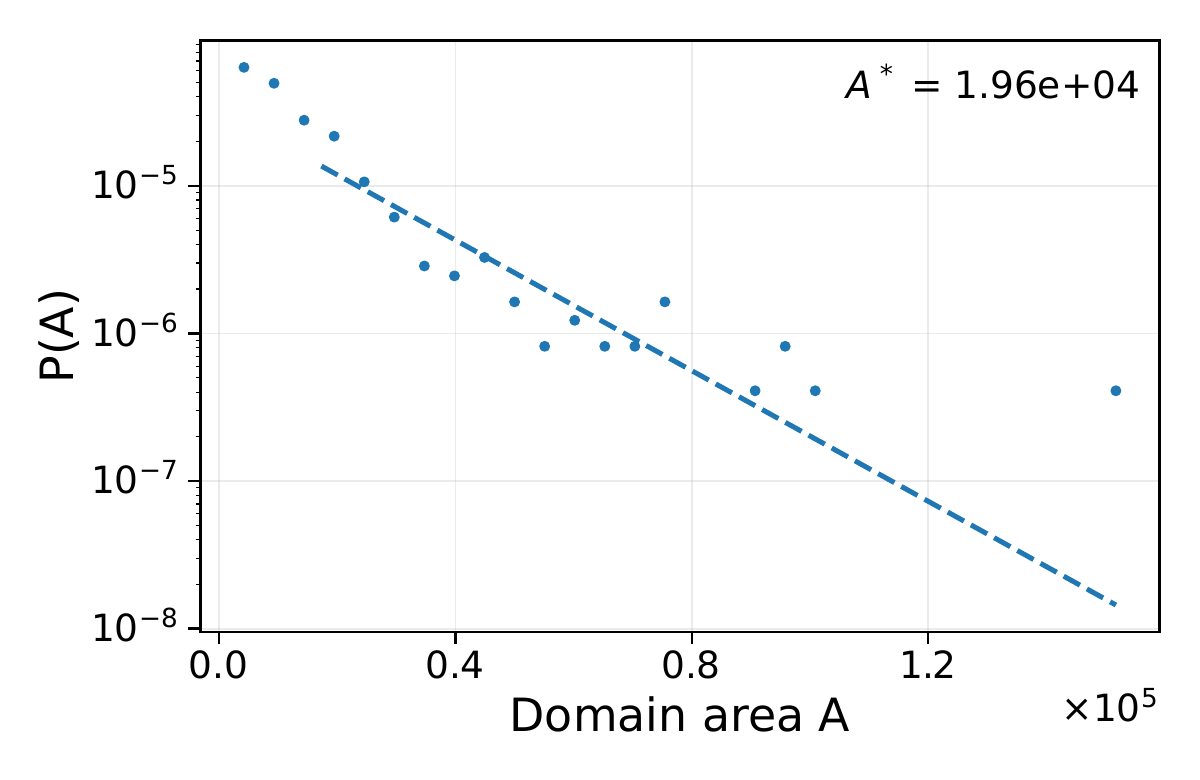}
    \label{fig:PA_tail_kt4000}
}
\hspace{0.04\linewidth}
\subcaptionbox{}{%
    \includegraphics[width=0.38\linewidth]{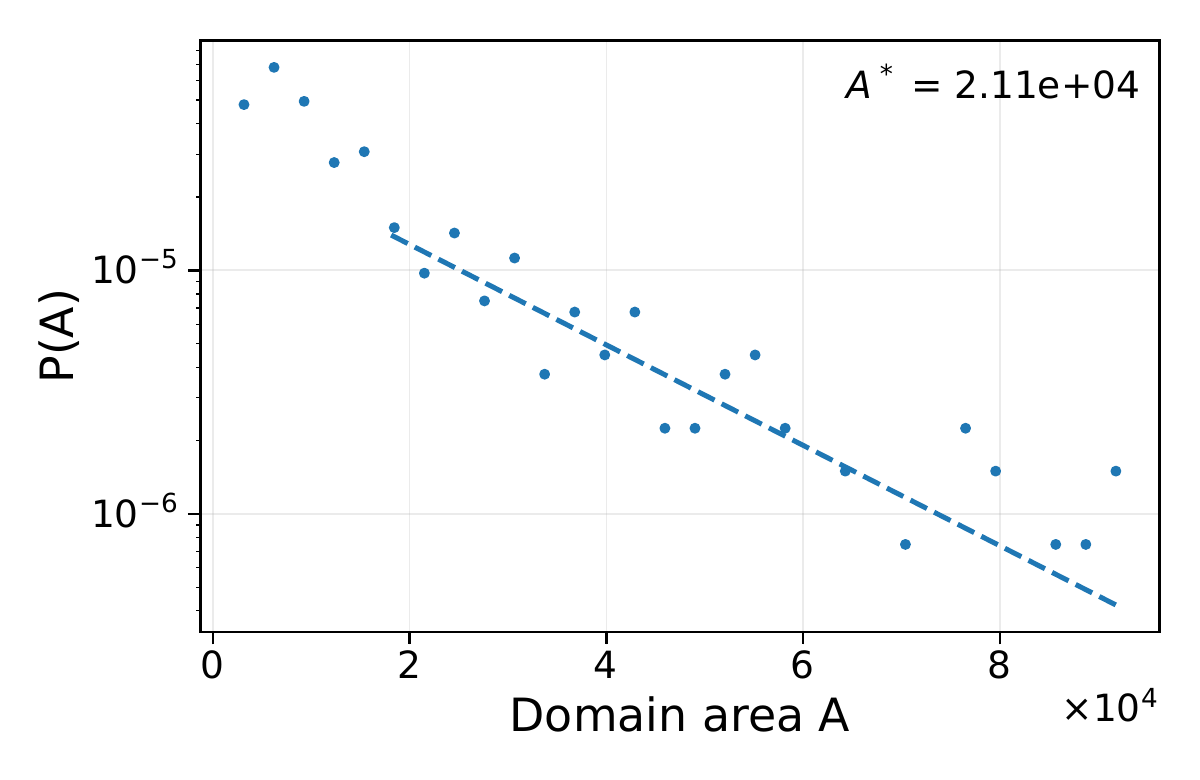}
    \label{fig:PA_tail_kt8000}
}
}

\caption{
Domain-area distribution $P(A)$ at the final state with exponential tail fits for different stiffness values:
(A) $k_t=200$,
(B) $k_t=500$,
(C) $k_t=1000$,
(D) $k_t=4000$, and
(E) $k_t=8000$.
The tail of $P(A)$ is well described by an exponential form for all values of $k_t$.
}
\label{fig:PA_expfit_tail_all_supp}

\end{figure*}

\clearpage
\bibliographystyle{apsrev4-2}
\bibliography{main_reference}

\end{document}